\documentclass[11pt,a4paper]{article}

\usepackage[margin=25mm]{geometry}
\usepackage[T1]{fontenc}
\usepackage{lmodern}
\usepackage{microtype}
\usepackage{amsmath,amssymb,amsfonts}
\usepackage{amsthm}
\usepackage{mathrsfs}

\usepackage{graphicx}
\usepackage{multirow}
\usepackage{booktabs}
\usepackage{tabularx}
\usepackage{array}
\usepackage{placeins}

\usepackage[title]{appendix}
\usepackage{xcolor}
\usepackage{textcomp}
\usepackage{manyfoot}
\usepackage{enumitem}
\usepackage{url}

\usepackage{authblk}
\usepackage[round,authoryear]{natbib}
\usepackage[hidelinks]{hyperref}
\usepackage{orcidlink}

\theoremstyle{plain}
\newtheorem{proposition}{Proposition}
\newtheorem{lemma}{Lemma}
\newtheorem{corollary}{Corollary}

\theoremstyle{definition}
\newtheorem{definition}{Definition}

\theoremstyle{remark}
\newtheorem{remark}{Remark}

\title{Robust Portfolio Optimization under Carbon Intensity
Uncertainty: Emissions Attribution and Data Reliability}

\author[1]{Ehsan Pouryousefzadeh%
\ \orcidlink{0009-0008-8449-9473}%
\thanks{Corresponding author:
\href{mailto:ehsan.pouryousefzadeh@polimi.it}
{ehsan.pouryousefzadeh@polimi.it}}}

\author[1]{Mohsen Jalaeian Farimani%
\ \orcidlink{0000-0002-4910-309X}%
\thanks{\href{mailto:mohsen.jalaeian@polimi.it}
{mohsen.jalaeian@polimi.it}}}

\author[2]{Mostafa Khosh Chehre%
\ \orcidlink{0000-0001-7667-507X}%
\thanks{\href{mailto:mostafa.khosh@polimi.it}
{mostafa.khosh@polimi.it}}}

\affil[1]{Department of Electronics, Information and
Bioengineering (DEIB),\\
Politecnico di Milano, Milan, Italy}

\affil[2]{Department of Civil and Environmental
Engineering (DICA),\\
Politecnico di Milano, Milan, Italy}

\date{}

\begin{document}

\maketitle

\begin{abstract}
Carbon-capped portfolio mandates bound the weighted-average carbon intensity (WACI) of a portfolio, but the intensity coefficients are not uniquely defined: the same facility emissions yield different company totals under different attribution conventions, and the underlying records differ in reliability and timing. We construct uncertainty sets for these constraint coefficients from the spread between equity-share and full-facility attribution of facility emissions, refine them by evidence-reliability tiers, and admit only records available at the decision date. The sets yield box and budgeted robust carbon constraints in empirical and Wasserstein Mean--Conditional Value-at-Risk portfolio selection. For the support-constrained Wasserstein problem we characterize exactly when the support constraint is inactive for a given decision, and give a radius, computable before solving, below which the robust and penalized problems have the same optimal portfolios. In monthly out-of-sample backtests for 20 U.S. electric utilities over 2020--2024, portfolios meeting the cap on nominal coefficients exceed it in all 60 months under full-facility attribution, partly by construction; against a cap re-based on the same convention, the nominal Wasserstein portfolio still exceeds it in 25 months. Attribution-informed box constraints exceed the original cap in at most 6 months, by at most 0.09\%; a uniformly tightened cap of matched conservatism exceeds it in up to 23 months at a higher ex-ante price, whereas a cap stated on full-facility coefficients complies at a lower price. In semi-synthetic experiments, the benefit of reliability-dependent sets depends on how conservatism is matched. Compliance is assessed against an alternative attribution and simulated values, not validated emissions.

\end{abstract}

\noindent\textbf{Keywords:}
Robust optimization; Uncertain constraint coefficients; Emissions attribution; Data reliability; Carbon-constrained portfolio optimization; Distributionally robust optimization

\section{Introduction}
\label{sec:intro}

Carbon-capped portfolio mandates require the weighted-average carbon intensity (WACI) of a portfolio to stay below a fraction of that of a benchmark, as in the EU Climate Transition and Paris-aligned Benchmarks, which measure intensity per unit of enterprise value including cash \citep{euBenchmarks2020}. We study a cap of this form on Scope~1 emissions per unit of revenue; it is not an implementation of those benchmarks. Caps of this kind are one way in which investors implement decarbonization commitments, so whether a mandate's stated carbon reduction holds for the portfolio actually held depends on the coefficients used to verify it. In optimization terms the mandate is a linear constraint whose coefficients, the carbon intensities of the issuers, are uncertain. Robust optimization handles uncertain constraint coefficients by requiring the constraint to hold for every coefficient vector in an uncertainty set \citep{soyster1973,benTalNemirovski1999,bertsimasSim2004}. The tractable counterparts are well understood; how the set should be constructed when the uncertainty is not statistical noise around a true value has received less attention.

For carbon coefficients this is the typical case. Data providers largely agree on direct (Scope~1) emissions \citep{busch2022}, yet a company-level total depends on the consolidation convention under which facility emissions are attributed to it: equity share, financial control, or operational control \citep{ghgProtocol2004}. Where generating assets are jointly owned, these conventions give very different totals for the same facilities. Figures used in finance are often estimated by data vendors, and estimates differ systematically from disclosures \citep{kalesnik2022,aswani2024}; figures also become public with a lag. These are alternative readings of the same data, each tied to a date at which it became available, not sampling error that more observations would reduce. EPA's Greenhouse Gas Reporting Program (GHGRP), for instance, attributes the two plants of the Ohio Valley Electric Corporation (OVEC) in full to American Electric Power (AEP) from reporting year 2019, whereas AEP reports an ownership share of 43.47\% \citep{aep10k2023}. Across the 20 utilities studied here, counting every linked facility in full exceeds the equity-share total by a median factor above two for three issuers. A portfolio that meets a cap under one convention can therefore fail it under another. Coefficient uncertainty is thus an operational risk in implementing transition-oriented mandates; it is distinct from uncertainty about climate-policy trajectories or carbon prices, which we do not model.

This paper asks how the uncertainty set of a constraint coefficient should be built when the coefficient depends on an accounting convention and on the records available at the decision date, and what robustification against it achieves and costs. We address three research questions.
\begin{enumerate}[label=(RQ\arabic*), leftmargin=3.2em]
\item To what extent do portfolios that meet a nominal carbon cap stay compliant under an alternative attribution convention, and at what cost do attribution-informed robust constraints restore compliance?
\item Under what conditions do reliability-dependent uncertainty sets improve constraint satisfaction over uniform sets, and how sensitive is that comparison to how conservatism is matched?
\item Under what explicit condition does the support-constrained Wasserstein Mean--CVaR problem have the same optimal value as its penalized form, and how restrictive is it in practice?
\end{enumerate}

The box and budgeted robust counterparts \citep{soyster1973,bertsimasSim2004} and the linear-programming reformulation of Wasserstein Mean--CVaR problems \citep{mohajerinEsfahaniKuhn2018_wassersteinDRO} are established tools, which we use as building blocks. The paper makes four contributions.
\begin{enumerate}[label=(C\arabic*), leftmargin=2.6em]
\item \emph{Attribution-informed uncertainty modelling.} We construct uncertainty sets for carbon-constraint coefficients from the spread between two attribution conventions applied to the same facility inventory, refine them by reliability tiers that a deterministic rule assigns to heterogeneous evidence, and admit only records available at the decision date (Section~\ref{sec:uncertainty}). The set parameters are stated policy choices.
\item \emph{Attribution robustness.} For 20 U.S. electric utilities over 2020--2024, portfolios that meet the cap on nominal coefficients exceed it in all 60 out-of-sample months under full-facility attribution, partly by construction; against a cap re-based on the same convention, the nominal Wasserstein portfolio still exceeds it in 25 months. Attribution-informed box constraints exceed the original cap in at most 6 months, by at most 0.09\%, at an ex-ante price of 4--6\% of the nominal objective. A uniform tightening of matched conservatism complies less often at a higher price, whereas a cap stated on full-facility coefficients complies in every month at a lower price (Section~\ref{sec:e1}).
\item \emph{Reliability information and matching sensitivity.} In a semi-synthetic design with controlled quality of the tier signal, correct tiers reduce cap violations by 10 to 18 percentage points when conservatism is matched at the optimized portfolios, but are indistinguishable from uniform sets for two of three tier mixes under benchmark-weighted matching, under which uninformative, reversed, or perturbed tiers are worse (Section~\ref{sec:e2}).
\item \emph{An exact support condition and a radius computable before solving.} Building on transport and regularization results for type-1 Wasserstein balls, we characterize exactly when the support constraint $r\ge-\mathbf{1}$ of the Mean--CVaR problem is inactive for a given decision, counting tied largest positions (Proposition~\ref{prop:threshold}), and give a radius, computed from the sample before solving, below which the robust and penalized problems have the same optimal value and the same optimal portfolios (Proposition~\ref{prop:apriori}). In E3 the exact condition holds at every date and radius, and the radius, between 0.067 and 0.080, covers the backtest radius at every date (Section~\ref{sec:e3}).
\end{enumerate}
The scope is Scope~1 emissions of U.S.-listed electric utilities, a sector in which joint ownership of generating assets makes attribution conventions diverge. Section~\ref{sec:literature} positions the work, Section~\ref{sec:uncertainty} defines the evidence record, the tiers, and the uncertainty sets, Sections~\ref{sec:framework} and~\ref{sec:analytical} state the robust problem and the analytical results, Section~\ref{sec:data} describes the data and the design, Section~\ref{sec:results} reports the results, and Sections~\ref{sec:discussion} and~\ref{sec:conclusion} discuss and conclude. Proofs are in Appendix~\ref{app:proofs}; data processing, the documentary-pilot coding, and implementation details are in the supplementary material.

\section{Related literature}
\label{sec:literature}

\paragraph{Uncertain constraint coefficients.}
Robust linear constraints with coefficients in a set go back to \citet{soyster1973}, whose box counterpart places each coefficient at its worst value, and were developed for ellipsoidal sets by \citet{benTalNemirovski1999}. Budgeted sets limit the number of coefficients that deviate simultaneously and admit a linear counterpart with a probabilistic interpretation under independence \citep{bertsimasSim2004}. In this literature the set is an input, typically scaled to an estimated error distribution or, in data-driven constructions, calibrated to statistical tests on observed data \citep{bertsimasGuptaKallus2018}; we construct it from competing accounting conventions and from records of different reliability.

\paragraph{Distributionally robust portfolio optimization.}
CVaR admits a linear-programming representation over scenarios \citep{rockafellarUryasev2000}, and robust counterparts for CVaR portfolio selection are given by \citet{quarantaZaffaroni2008}. Wasserstein distributionally robust optimization (DRO) yields finite-sample guarantees and tractable reformulations for piecewise-affine losses \citep{mohajerinEsfahaniKuhn2018_wassersteinDRO,gaoKleywegt2023} and has been applied to mean--variance \citep{blanchet2022}, multi-period \citep{wuSun2023}, and copula-based portfolio selection \citep{fanJiLejeune2024}; under high ambiguity the equally weighted portfolio becomes optimal \citep{pflug2012}. In a data-driven building-energy allocation problem, positive Wasserstein radii changed the optimal allocations without lowering out-of-sample mean shortage \citep{Pouryousefzadeh2027}, so that the effect of ambiguity on decisions and on realized outcomes has to be assessed separately. For type-1 Wasserstein balls, the worst-case expectation of a Lipschitz loss is at most its empirical value plus the radius times the Lipschitz constant, with equality for convex losses on the whole space; on restricted supports equality can fail (\citealp{mohajerinEsfahaniKuhn2018_wassersteinDRO}; \citealp[Theorems~5 and~10 of the corrected version]{kuhn2019}). \citet{wuLiMao2026} extend the equality to general risk functionals, \citet{gaoChenKleywegt2024} show that for bounded supports the regularization is accurate below some radius threshold, which they do not give explicitly, and \citet{chuLinToh2026} give sufficient conditions on general sample spaces. \citet[Section~7]{mohajerinEsfahaniKuhn2018_wassersteinDRO} study the Mean--CVaR portfolio model used here, including the support $r\ge-\mathbf{1}$, and show that the optimal portfolios converge to the equally weighted portfolio as the radius grows (their Proposition~7.2). Propositions~\ref{prop:threshold} and~\ref{prop:apriori} specialize these transport and regularization mechanisms to the Mean--CVaR portfolio loss on returns bounded below by $-100\%$, where the piecewise-affine structure gives an exact condition for a given decision and an explicit radius that can be computed before solving.

\paragraph{Uncertain sustainability inputs in portfolio selection.}
Carbon-aware portfolio construction ranges from decarbonized index tracking \citep{andersson2016} to net-zero alignment \citep{boltonKacperczykSamama2022}, and carbon risk is priced in the cross-section of returns \citep{boltonKacperczyk2021}. Table~\ref{tab:positioning} compares the five studies closest to ours. Two features distinguish the present study: the uncertainty stems from the spread between attribution conventions within one facility inventory rather than from measurement error, rating disagreement, or future carbon prices, and it enters the coefficients of a hard carbon constraint rather than the objective.

\begin{table}[htbp]
\centering
\caption{Closest studies on uncertain sustainability inputs in portfolio selection. Entries summarize each study's main formulation; ``not specified'': not stated in the paper; ``not applicable'': no empirical data are used}
\label{tab:positioning}
\footnotesize
\setlength{\tabcolsep}{2.5pt}
\renewcommand{\arraystretch}{1.12}
\begin{tabularx}{\textwidth}{>{\raggedright\arraybackslash}p{1.55cm}>{\raggedright\arraybackslash}X>{\raggedright\arraybackslash}X>{\raggedright\arraybackslash}p{1.6cm}>{\raggedright\arraybackslash}p{1.85cm}>{\raggedright\arraybackslash}X>{\raggedright\arraybackslash}p{1.8cm}}
\toprule
Study & Source of uncertainty & Representation & Where it enters & Risk--return model & Empirical evaluation & Information availability \\
\midrule
\citet{benedetti2021} & Future carbon-pricing scenarios for fossil-fuel producers & 36 probability-weighted scenarios translated into Black--Litterman views & Expected returns (objective) & Bayesian mean--variance & MSCI World constituents; views on 57 producers and 56 efficiency stocks & Not specified \\
\addlinespace[2pt]
\citet{chenGerickJin2025} & Choice of carbon risk metric (intensity or Brown-Green-Score); metric values deterministic & None & Hard constraint on portfolio carbon risk & Continuous-time expected utility & Numerical illustration with one risk-free and two risky assets & Not applicable \\
\addlinespace[2pt]
\citet{mullerJoubrel2025} & ESG-related ambiguity in expected returns & Ellipsoid for expected returns shaped by given ESG scores & Expected returns (objective) & Robust mean--variance & Analytical results with numerical illustration & Not applicable \\
\addlinespace[2pt]
\citet{lauriaEtAl2026_meanCvarEsgDisagreement} & Disagreement among ESG scores of five rating agencies & Wasserstein ball around the empirical distribution of returns and ESG scores & ESG term in the objective & Mean--CVaR, Wasserstein DRO & 303 European stocks, out-of-sample 2017--2024 & Not specified \\
\addlinespace[2pt]
\citet{qureshiGao2026} & Measurement error in reported and imputed emission intensities & $\ell_p$-norm balls scaled by multiple-imputation dispersion & Emission penalty on expected returns (objective) & Robust mean--variance and CVaR & U.S. large-cap equities, monthly rebalancing & Latest disclosed year carried forward \\
\addlinespace[2pt]
This study & Spread between equity-share and full-facility attribution; evidence reliability & Issuer-specific intervals in box and budgeted sets, refined by reliability tiers & Coefficients of a hard WACI cap & Empirical and Wasserstein Mean--CVaR & 20 U.S. utilities, out-of-sample 2020--2024; semi-synthetic tiers & As-of rule; first-reported revenue; GHGRP release schedule \\
\bottomrule
\end{tabularx}
\end{table}

\paragraph{Carbon data quality.}
ESG ratings diverge mainly because of differences in measurement \citep{berg2022}, and uncertainty about ESG ratings affects investors' demand for stocks and the relation between ratings and expected returns \citep{avramov2022}; for carbon data, providers agree closely on Scope~1 and much less on indirect scopes \citep{busch2022}. Vendor-estimated emissions are poor substitutes for disclosed ones \citep{kalesnik2022}, and whether the reported relation between emissions and returns is driven by estimated figures is disputed \citep{aswani2024,boltonKacperczyk2024comment,aswani2024reply}. Voluntary assurance is associated with more transparent carbon disclosure \citep{suhardiantoEtAl2026_sustainabilityAssuranceCarbonTransparency}, and assurance levels, providers, and lags differ across companies and countries \citep{delgadoSanchez2026}. Our uncertainty sets provide a mechanism through which these data properties enter a portfolio constraint.

\section{Carbon data reliability and uncertainty modelling}
\label{sec:uncertainty}

\subsection{Terms and the carbon evidence record}
\label{sec:cer}

\emph{Scope~1 emissions} are direct greenhouse-gas emissions from sources owned or controlled by the reporting entity, in tonnes of CO$_2$-equivalent, with the organizational boundary set by one of the consolidation approaches of the GHG Protocol: operational control, financial control, or equity share \citep{ghgProtocol2004}. An \emph{attribution convention} is the rule by which facility emissions are assigned to a company. We use two. The \emph{equity-share} total weights each facility linked to an issuer by the ownership share reported in EPA's parent-company data; the \emph{full-facility} total counts each linked facility in full, an alternative attribution scenario within the same facility inventory rather than a GHG Protocol consolidation approach. The \emph{as-of date} of a figure is the earliest date on which it was public and could have entered a decision, and a \emph{revision} is any later change to a disclosed figure.

\begin{definition}[Carbon Evidence Record]\label{def:cer}
A Carbon Evidence Record (CER) for issuer $i$ is a tuple
\[
\mathrm{CER}_i = \big(\text{entity},\ \text{metric},\ \text{boundary},\ E_i,\ \text{unit},\ p_i,\ a_i,\ \text{evidence},\ \text{method},\ A_i,\ k_i\big),
\]
where $E_i$ is the Scope~1 value, $p_i$ the end of the reporting period, $a_i$ the as-of date, \emph{evidence} a pointer to the source (a verified verbatim span with document identifier and page, or the identifier and release of a structured data set), \emph{method} $\in\{\text{reported},\text{reconstructed}\}$, $A_i\in\{\text{none},\text{limited},\text{reasonable}\}$ the assurance level, and $k_i\in\{1,2,3,4\}$ the reliability tier.
\end{definition}

The as-of date follows a fixed rule: the SEC filing acceptance date for filed documents, the release date for structured data sets, and otherwise the earliest verifiable publication date of the document or, failing that, a documentary proxy (a date evidenced in the document). A record's as-of date is the latest of its components, $a_i=\max\{a^{E}_i,a^{\mathrm{own}}_i,a^{\mathrm{qual}}_i\}$, for the emissions value, the ownership and linkage data, and any qualification data such as assurance or corroboration. Where no date can be established, a source-specific availability rule is used (Section~\ref{sec:data}).

\subsection{Data sources and their status}
\label{sec:sources}

Two kinds of source are combined. \emph{Issuer disclosures} are, for U.S. companies, mainly voluntary sustainability reports and questionnaire responses; the SEC's 2024 climate-disclosure rules \citep{sec2024rule} were not defended from March 2025, and their rescission was proposed in May 2026 \citep{sec2026rescission}. \emph{Official facility data} come from EPA's GHGRP, which covers facilities above reporting thresholds \citep{epaGhgrpScope} and whose reporting EPA proposed in September 2025 to end for most source categories \citep{epa2025ghgrp}. In the tier rule below, official data corroborate issuer disclosures, which is one route to Tier~1, reasonable assurance being the other, and they are the source of reconstructed records.

\subsection{Reliability tiers}
\label{sec:tiers}

Tier assignment is deterministic given the record's fields and three policy parameters. Let $t$ be the decision date and define the following indicators.
\begin{itemize}[leftmargin=1.5em]
\item \emph{Timeliness} $V_i$: $a_i\le t$ and $t-p_i\le L_{\max}$, where $L_{\max}$ is the maximum admissible reporting age.
\item \emph{Directness} $D_i\in\{\text{direct},\text{reconstructed},\text{none}\}$: \emph{direct} if a verified span states an issuer-level Scope~1 total for $p_i$; \emph{reconstructed} if the value is obtained by a documented aggregation, such as a roll-up of linked facility emissions or a sum of reported components; \emph{none} otherwise.
\item \emph{Boundary} $B_i$: \emph{stated} if the sources name the consolidation approach, \emph{unstated} otherwise.
\item \emph{Linkage} $L_i$: \emph{strong} if each facility linked to the issuer is matched through an identifier chain (GHGRP facility, Facility Registry Service identifier, and a parent company that is the issuer or a subsidiary listed in its annual-report exhibit); \emph{weak} if any link relies on name similarity alone.
\item \emph{Corroboration ratio} $\psi_i=\hat E^{\mathrm{GHGRP}}_i/E_i$, where $\hat E^{\mathrm{GHGRP}}_i$ is the sum of linked facility emissions for the same year, scaled by ownership share when the issuer reports on an equity-share basis. Because GHGRP covers only U.S. facilities above a threshold, $\psi_i<1$ is expected; $\psi_i>1+\epsilon_{\mathrm{tol}}$ indicates a conflict. The check is \emph{informative} when $\psi_i\ge\psi_{\min}$.
\end{itemize}

\paragraph{Input domains.} So that the rule is defined for every record, the indicators take values in fixed domains. (a) $\psi_i\in[0,\infty]\cup\{\text{n/a}\}$; it is n/a when no linked facility data exist or when issuer and facility boundaries cannot be reconciled, and a comparison involving n/a is false. (b) If $E_i=0$ and $\hat E^{\mathrm{GHGRP}}_i>0$, then $\psi_i=+\infty$; if both are zero, $\psi_i$ is n/a. (c) Unknown assurance is coded $A_i=\text{none}$. (d) A value without a verified evidence span is coded $D_i=\text{none}$. (e) Unknown linkage is coded weak and an unknown consolidation approach unstated. (f) An assurance level known only from the issuer's own declaration is coded at the declared level and flagged. Conventions (a)--(e) err toward the lower tier; (f) does not, which is why such records are flagged.

Table~\ref{tab:tier-rules} gives the rule, applied top to bottom with the first match deciding. The parameters $L_{\max}$, $\psi_{\min}$, and $\epsilon_{\mathrm{tol}}$ are policy choices, documented and varied in sensitivity analysis. Assurance alone confers Tier~1 only if it is reasonable assurance, and an assured value with an unresolved conflict is Tier~4.

\begin{table}[htbp]
\centering
\caption{Deterministic tier rule for Scope~1 records (first matching row applies)}
\label{tab:tier-rules}
\small
\renewcommand{\arraystretch}{1.15}
\begin{tabularx}{\textwidth}{
>{\raggedright\arraybackslash}p{1.2cm}
>{\raggedright\arraybackslash}X
>{\raggedright\arraybackslash}p{3.4cm}}
\toprule
\textbf{Tier} & \textbf{Condition} & \textbf{Treatment in optimization} \\
\midrule
Tier~4 & $\neg V_i$; or $D_i=\text{none}$; or $\psi_i>1+\epsilon_{\mathrm{tol}}$ after boundary reconciliation; or $D_i=\text{reconstructed}$ with $B_i=\text{unstated}$. & Excluded (Remark~\ref{rem:selection}). \\
Tier~3 & $D_i=\text{reconstructed}$. & Interval with half-width $\theta_{i,t}$ of~\eqref{eq:theta-policy}. \\
Tier~1 & $D_i=\text{direct}$, $B_i=\text{stated}$, and either ($A_i\ne\text{none}$, $L_i=\text{strong}$, $\psi_{\min}\le\psi_i\le 1+\epsilon_{\mathrm{tol}}$) or $A_i=\text{reasonable}$. & Nominal coefficient (reference tier). \\
Tier~2 & All remaining records ($D_i=\text{direct}$ but not Tier~1). & Interval with half-width $\theta^{\mathrm{meas}}_2$. \\
\bottomrule
\end{tabularx}
\end{table}

\begin{lemma}[The tier rule is well defined]\label{lem:tier}
For any values of the indicators $(V_i,D_i,B_i,L_i,A_i,\psi_i)$ in the domains stated above and of the parameters $(L_{\max},\psi_{\min},\epsilon_{\mathrm{tol}})$, the rule of Table~\ref{tab:tier-rules} assigns exactly one tier to each record, and the assignment depends only on these inputs.
\end{lemma}

Two implementations that agree on the coded fields therefore produce the same tier.

\paragraph{Admissibility.} A record is admissible at $t$ if its tier is 1, 2, or 3. For issuer disclosures and SEC filings, a revision published after $t$ is stored but does not change the record available at $t$; GHGRP values are taken from the retrieved data series under the availability rule of Section~\ref{sec:data}. Where issuer and official figures conflict, boundary reconciliation is attempted first, for example by scaling by ownership share; an unexplained conflict gives Tier~4.

\subsection{Attribution-informed, policy-parametrized uncertainty sets}
\label{sec:sets}

Carbon coefficients are observed once per issuer and period. There is no repeated sample around which a distributional ambiguity set could be centred, so we model their uncertainty with sets. Let $\hat c_{i,t}>0$ be the nominal coefficient of issuer $i$ at $t$ (Section~\ref{sec:framework}) and $c^{\mathrm{ref}}_{i,t}$ the coefficient that a Tier~1 record for the same issuer and period would give; Tier~1 is the reference tier and carries no interval. For issuers in Tiers~2 and~3 we assume
\begin{equation}
c^{\mathrm{ref}}_{i,t}\in\big[\hat c_{i,t}(1-\theta^{-}_{i,t}),\ \hat c_{i,t}(1+\theta_{i,t})\big],
\label{eq:interval}
\end{equation}
with relative half-widths $\theta_{i,t}\ge0$ and $\theta^-_{i,t}\in[0,1]$, and write $\delta_{i,t}=\theta_{i,t}\hat c_{i,t}$ for the upper absolute half-width. Only the upper half-width matters for a cap with nonnegative weights (Propositions~\ref{prop:box} and~\ref{prop:budget}), so $\theta^-_{i,t}$ is not specified.

The half-width has two components. The \emph{attribution component} applies where the facility attribution gap can be calculated, that is, for records reconstructed from linked facility data, as for every issuer-date in our data:
\[
g_{i,t}=\frac{E^{\mathrm{full}}_{i,y_t}}{E^{\mathrm{eq}}_{i,y_t}}-1,
\]
where $E^{\mathrm{full}}$ counts each linked facility in full, $E^{\mathrm{eq}}>0$ weights it by the reported ownership share, and $y_t$ is the latest reporting year admissible at $t$; since ownership shares in the roll-up do not exceed 100\%, $g_{i,t}\ge0$. The quantity $g_{i,t}$ is a calculated \emph{attribution sensitivity}, not a validated error bound: a third convention, such as operational control, can lie outside the interval the two totals span, and facilities below the reporting threshold, abroad, or not linked are missing from both. The \emph{measurement component} cannot be estimated from the public data used here (Section~\ref{sec:data-summary}) and is set by policy. The half-width is issuer- and time-dependent and uses only records admissible at $t$:
\begin{equation}
\theta_{i,t}=\min\big\{\theta^{\mathrm{meas}}_{k_{i,t}}+\mathbb{1}\{k_{i,t}=3\}\,\lambda\,\max(g_{i,t},0),\ \bar\theta\big\},\qquad \theta_{i,t}=0\ \text{if}\ k_{i,t}=1,
\label{eq:theta-policy}
\end{equation}
with $\theta^{\mathrm{meas}}_2=0.05$, $\theta^{\mathrm{meas}}_3=0.10$, $\lambda=0.5$, and $\bar\theta=1$, all policy choices. Before truncation at $\bar\theta$, the upper end of the interval for a Tier~3 record lies at the midpoint between the equity-share and full-facility coefficients plus the measurement allowance; the cap $\bar\theta$ truncates the half-widths of IDACORP and Portland General Electric (at 37 and 24 of the 60 decision dates). The sets are thus \emph{attribution-informed} and \emph{policy-parametrized}: they encode a stated view of how far an admissible coefficient may be from the reference value, not a validated accounting boundary or a calibrated bound, and robust constraints built on them carry the guarantee of Proposition~\ref{prop:box} relative to the stated set, not a probabilistic one. For a Tier~3 record the interval contains the full-facility coefficient $\hat c_{i,t}(1+g_{i,t})$ if and only if $\theta_{i,t}\ge g_{i,t}$, that is, if $(1-\lambda)g_{i,t}\le\theta^{\mathrm{meas}}_3$ and $g_{i,t}\le\bar\theta$. With $\lambda=0.5$ this requires $g_{i,t}\le0.2$. With $\lambda=1$ it requires only $g_{i,t}\le\bar\theta$, so the cap still leaves uncovered issuers whose full-facility emissions exceed $1+\bar\theta$ times their equity-share emissions; only without the cap is every full-facility coefficient covered.

\section{Robust portfolio optimization framework}
\label{sec:framework}

\subsection{Universe, carbon metric, and feasible set}

At each rebalancing date $t$, let $\mathcal{I}^{\mathrm{adm}}_t$ be the set of issuers with an admissible record and $m_t=|\mathcal{I}^{\mathrm{adm}}_t|$. Trading starts from the drift-adjusted pre-trade weights
\[
w^{\mathrm{pre}}_{i,t}=\frac{w_{i,t-1}(1+r_{i,t})}{\sum_jw_{j,t-1}(1+r_{j,t})},
\]
where $w_{t-1}$ are the post-trade weights chosen at the previous date and $r_{i,t}$ is the return of issuer $i$ over the month ending at $t$. Let $\mathcal{E}_t=\{i\notin\mathcal{I}^{\mathrm{adm}}_t : w^{\mathrm{pre}}_{i,t}>0\}$ be the held issuers that have left the admissible universe (forced exits), and $s_t=\sum_{i\in\mathcal{E}_t}w^{\mathrm{pre}}_{i,t}<1$ their total pre-trade weight. Pre-trade weights of newly admitted issuers are zero.

\paragraph{Carbon metric and cap.} The nominal coefficient is Scope~1 intensity,
\[
\hat c_{i,t} = \frac{E_i}{\mathrm{Rev}_i}\quad[\text{tCO}_2\text{e per USD million of revenue}],
\]
where $E_i$ comes from the record and $\mathrm{Rev}_i$ from the financial statements for the same period. Revenue carries its own as-of date $a^{\mathrm{Rev}}_i$, and $\hat c_{i,t}$ may be used at $t$ only if $\max\{a_i,a^{\mathrm{Rev}}_i\}\le t$. The constraint is on weighted-average carbon intensity (WACI), with cap
\[
C^{\max}_t = (1-\gamma_t)\sum_{j\in\mathcal{J}_t} b_{j,t}\,\hat c_{j,t},
\]
where $b_{j,t}$ are benchmark weights renormalized over constituents with admissible records and $\gamma_t\in[0,1)$ is the mandated reduction. Comparing a robust portfolio WACI with a nominal benchmark WACI is deliberately conservative. Section~\ref{sec:e1} also evaluates the portfolios against the cap re-based on full-facility benchmark coefficients, so that portfolio and cap use the same convention. WACI is linear in the weights; it controls the carbon intensity of the portfolio as measured, not the emissions of the issuers \citep{fraserFiedler2023}.

\paragraph{Feasible set.} The feasible set is
\begin{equation}
\mathcal{W}_t=\Big\{w\in\mathbb{R}^{m_t}_{+}:\ \mathbf{1}^\top w=1,\ \ w_i\le\bar w_{i,t},\ \ \sum_{i\in\mathcal{I}^{\mathrm{adm}}_t}|w_i-w^{\mathrm{pre}}_{i,t}|\le\kappa_t+s_t\Big\},
\label{eq:feasible-set}
\end{equation}
where $\bar w_{i,t}$ are position bounds and $\kappa_t$ is the discretionary turnover budget. Sales of forced exits, which total $s_t$, are not charged against $\kappa_t$, and redistributing their weight requires turnover of at least $s_t$ on $\mathcal{I}^{\mathrm{adm}}_t$, which the term $+s_t$ provides; a plain constraint $\|w_t-w^{\mathrm{pre}}_t\|_1\le\kappa_t$ can be infeasible after a downgrade even when the mandate is otherwise satisfiable. Because pre-trade weights drift, they can also exceed the position bounds; let $e_t=\sum_{i\in\mathcal{I}^{\mathrm{adm}}_t}(w^{\mathrm{pre}}_{i,t}-\bar w_{i,t})_+$ be this excess. The first portfolio is built from cash, without a turnover constraint.

\begin{lemma}[Feasibility under forced exits]\label{lem:turnover}
If $\sum_{i\in\mathcal{I}^{\mathrm{adm}}_t}\bar w_{i,t}\ge1$, $s_t<1$, and $e_t\le\kappa_t/2$, then $\mathcal{W}_t\ne\emptyset$. In particular, if the pre-trade weights satisfy the position bounds ($e_t=0$), then $\mathcal{W}_t\ne\emptyset$ for every $\kappa_t\ge0$.
\end{lemma}

Under the conditions of Lemma~\ref{lem:turnover}, infeasibility can arise only from the carbon constraint, so an infeasible problem signals that the mandate and the admissible evidence are inconsistent; the cap, the uncertainty sets, and the radius are never relaxed to restore feasibility.

\begin{remark}[Selection through exclusion]\label{rem:selection}
Excluding Tier~4 issuers is a selection on data availability, which is unlikely to be random, so it changes the risk profile and benchmark-relative exposure of the portfolio, not only its carbon figure; the excluded benchmark weight and the resulting tracking error should be reported. An alternative is penalized inclusion with a punitive coefficient, such as an upper sector quantile of admissible intensities, and a cap on aggregate weight.
\end{remark}

\subsection{Robust carbon constraints}
\label{sec:robust-constraints}

\begin{proposition}[Box counterpart; \citealp{soyster1973}]\label{prop:box}
Let $\mathcal{U}^{\mathrm{box}}_t=\prod_i[\hat c_{i,t}(1-\theta^-_{i,t}),\ \hat c_{i,t}+\delta_{i,t}]$. For $w\ge0$,
\[
\max_{c\in\mathcal{U}^{\mathrm{box}}_t}\ \sum_i w_i c_i \;=\; \sum_i w_i\tilde c_{i,t},\qquad \tilde c_{i,t}=\hat c_{i,t}(1+\theta_{i,t}).
\]
Hence the robust constraint $\sum_i w_i c_i\le C^{\max}_t$ for all $c\in\mathcal{U}^{\mathrm{box}}_t$ is equivalent to $\sum_i w_i\tilde c_{i,t}\le C^{\max}_t$.
\end{proposition}

The box places every uncertain coefficient at its upper end simultaneously. A budgeted set limits this conservatism.

\begin{proposition}[Budgeted counterpart; \citealp{bertsimasSim2004}]\label{prop:budget}
Let $\mathcal{U}^{\Gamma}_t=\{c: c_i=\hat c_{i,t}+\delta_{i,t}z_i,\ z\in[-1,1]^{m_t},\ \sum_i|z_i|\le\Gamma_t\}$ with $\Gamma_t\in[0,m_t]$. For $w\ge0$, the constraint $\sum_i w_ic_i\le C^{\max}_t$ for all $c\in\mathcal{U}^\Gamma_t$ holds if and only if there exist $\pi\ge0$ and $p\in\mathbb{R}^{m_t}_+$ such that
\begin{equation}
\sum_i w_i\hat c_{i,t}+\Gamma_t\pi+\sum_i p_i\le C^{\max}_t,\qquad \pi+p_i\ge\delta_{i,t}w_i\quad\forall i.
\label{eq:budget-rc}
\end{equation}
For $\Gamma_t=0$ this is the nominal constraint; for $\Gamma_t\ge m_t$ it is the box constraint of Proposition~\ref{prop:box}.
\end{proposition}

If the deviations $z_i$ are independent and symmetrically distributed, the probability that the nominal-plus-deviation WACI exceeds the cap under~\eqref{eq:budget-rc} is at most $\exp(-\Gamma_t^2/(2n_u))$, where $n_u$ is the number of issuers with $\delta_{i,t}>0$ \citep{bertsimasSim2004}. Independence across issuers is a strong assumption for carbon data, and the attribution deviations are one-sided, so the bound does not apply here even under independence; we read $\Gamma_t$ as a conservatism parameter. For a fixed portfolio, $\Gamma_t$ restricts the worst case only if it is smaller than the number of holdings with positive half-width; the budgeted and box problems can nevertheless have different optimal portfolios, because the budgeted constraint admits portfolios that the box constraint excludes (Section~\ref{sec:e1}).

\subsection{Mean--CVaR problem}

Let $\hat r_{t,1},\dots,\hat r_{t,N_t}\in\mathbb{R}^{m_t}$ be the simple returns in the rolling estimation window ending at $t$, with empirical distribution $\widehat{\mathbb{P}}_t=N_t^{-1}\sum_n\delta_{\hat r_{t,n}}$ and mean $\hat\mu_t$. Using the representation of \citet{rockafellarUryasev2000}, the empirical problem is
\begin{align}
\min_{w,\tau,u}\quad & \rho_t\Big(\tau+\frac{1}{(1-\alpha)N_t}\sum_{n=1}^{N_t}u_n\Big)-\hat\mu_t^\top w \label{eq:baseline-mean-cvar}\\
\text{s.t.}\quad & u_n\ge-\hat r_{t,n}^\top w-\tau,\quad u_n\ge0,\qquad n=1,\dots,N_t, \label{eq:cvar-slack}\\
& w\in\mathcal{W}_t,\qquad \textstyle\sum_i w_i\tilde c_{i,t}\le C^{\max}_t\quad\text{(or the budgeted form~\eqref{eq:budget-rc})}, \label{eq:baseline-carbon-cap}
\end{align}
where $\rho_t>0$ weights downside risk against expected return and $\alpha\in(0,1)$ is the CVaR level. All constraints are linear.

\subsection{Wasserstein robustification of the return distribution}
\label{sec:wasserstein}

For a given $(w,\tau)$, define the scenario loss
\begin{equation}
\ell(r;w,\tau)=-r^\top w+\rho\,\tau+\frac{\rho}{1-\alpha}\big(-r^\top w-\tau\big)_+=\max_{k=1,2}\big\{a_k^\top r+b_k\big\},
\label{eq:loss}
\end{equation}
with $a_1=-w$, $b_1=\rho\tau$, $a_2=-\beta w$, $b_2=-\rho\alpha\tau/(1-\alpha)$, and $\beta=1+\rho/(1-\alpha)$; time subscripts are dropped. Then $\min_\tau\mathbb{E}_{\mathbb{P}}[\ell]=\rho\,\mathrm{CVaR}^{\mathbb{P}}_\alpha(-r^\top w)-\mathbb{E}_{\mathbb{P}}[r^\top w]$. Let $\mathcal{B}_\varepsilon=\{\mathbb{Q}\in\mathcal{M}(\Xi): d_W(\mathbb{Q},\widehat{\mathbb{P}})\le\varepsilon\}$ be the type-1 Wasserstein ball with transport cost $\|r-r'\|_1$ on the support $\Xi=\{r\in\mathbb{R}^m: r\ge-\mathbf{1}\}$; simple returns cannot fall below $-100\%$, so every sample point $\hat r_n$ lies in $\Xi$. The robust problem is
\begin{equation}
\min_{w\in\mathcal{W}_t,\ \tau}\ \sup_{\mathbb{Q}\in\mathcal{B}_\varepsilon}\ \mathbb{E}_{\mathbb{Q}}\big[\ell(r;w,\tau)\big]\qquad\text{s.t. the carbon constraint in~\eqref{eq:baseline-carbon-cap}}.
\label{eq:dro-mean-cvar}
\end{equation}
Placing $\tau$ outside the supremum gives an upper bound on the worst-case Mean--CVaR, as in \citet{mohajerinEsfahaniKuhn2018_wassersteinDRO}; the bound is tight whenever the minimum over $\tau$ and the supremum over $\mathbb{Q}$ can be interchanged.

\section{Analytical results and tractable reformulations}
\label{sec:analytical}

The first two results restate known reformulations in our notation, because the third refers to their variables. \citet{mohajerinEsfahaniKuhn2018_wassersteinDRO} parameterize CVaR by the tail probability, whereas $\alpha$ here is the confidence level, so the constants $b_k$ differ in form but not in substance.

\begin{proposition}[Linear-programming form; \citealp{mohajerinEsfahaniKuhn2018_wassersteinDRO}]\label{prop:lp}
Problem~\eqref{eq:dro-mean-cvar} is equivalent to the linear program
\begin{align*}
\min_{w,\tau,\lambda,s,\gamma}\quad & \lambda\varepsilon+\frac1N\sum_{n=1}^N s_n\\
\text{s.t.}\quad & b_k-\beta_k\,\hat r_n^\top w+\gamma_{nk}^\top(\mathbf{1}+\hat r_n)\le s_n, && n=1,\dots,N,\ k=1,2,\\
& -\lambda\mathbf{1}\le\gamma_{nk}-\beta_k w\le\lambda\mathbf{1},\quad \gamma_{nk}\in\mathbb{R}^m_+, && n=1,\dots,N,\ k=1,2,\\
& w\in\mathcal{W}_t,\quad\text{carbon constraint in~\eqref{eq:baseline-carbon-cap}},
\end{align*}
with $\beta_1=1$, $\beta_2=\beta$, and $b_k$ as in~\eqref{eq:loss}.
\end{proposition}

\begin{corollary}[Regularization form without support constraint; \citealp{mohajerinEsfahaniKuhn2018_wassersteinDRO}]\label{cor:reg}
If the support constraint is removed ($\Xi=\mathbb{R}^m$), then for $w\ge0$
\[
\sup_{\mathbb{Q}\in\mathcal{B}_\varepsilon}\mathbb{E}_{\mathbb{Q}}[\ell(r;w,\tau)]=\mathbb{E}_{\widehat{\mathbb{P}}}[\ell(r;w,\tau)]+\varepsilon\beta\max_i w_i.
\]
\end{corollary}

The identity is exact because $\ell$ is convex and piecewise affine in $r$ and the support is the whole space; $\beta\max_iw_i$ is the Lipschitz constant of $\ell$ with respect to the $\ell_1$ transport cost. For a general Lipschitz loss, or on a restricted support, the right-hand side is only an upper bound \citep[Theorems~5 and~10]{kuhn2019}.

The program of Proposition~\ref{prop:lp} has $2Nm$ auxiliary variables $\gamma_{nk}$. The next two results characterize when the support constraint changes nothing, so that these variables can be dropped: exactly for a fixed decision, and through a radius computable before solving for the optimization problem.

\begin{proposition}[When the support constraint is inactive for a fixed decision]\label{prop:threshold}
Let the sample points lie in $\Xi$. Fix $w\ge0$ with $w\ne0$ and $\tau\in\mathbb{R}$, let $\mathcal{I}^\star=\arg\max_iw_i$ be the set of largest positions, and let $\mathcal{T}=\{n:-\hat r_n^\top w-\tau\ge0\}$ be the scenarios in the tail piece of~\eqref{eq:loss}. The worst-case expectation over the support-restricted ball equals the expression in Corollary~\ref{cor:reg} if and only if
\[
\varepsilon\le C(w,\tau):=\frac1N\sum_{n\in\mathcal{T}}\sum_{i\in\mathcal{I}^\star}\big(1+\hat r_{n,i}\big).
\]
\end{proposition}

With a unique largest position, $C(w,\tau)$ is the transport capacity of the tail scenarios in that coordinate; with ties, the capacities of all largest positions add up. Proposition~\ref{prop:threshold} concerns a fixed decision $(w,\tau)$, since both $\mathcal{I}^\star$ and $\mathcal{T}$ depend on it. Its consequence for the optimization problem is the following.

\begin{corollary}[Consequence for the optimal solution]\label{cor:threshold-opt}
Let $F(w,\tau)$ be the worst-case objective over the support-restricted ball and $F_{\mathrm{pen}}(w,\tau)$ the expression of Corollary~\ref{cor:reg}, both minimized over the same feasible set. Then (i) $F\le F_{\mathrm{pen}}$ everywhere, so the optimal value of the penalized problem is an upper bound on that of the robust problem; (ii) if the robust problem has an optimal solution $(w^\circ,\tau^\circ)$ at which the condition of Proposition~\ref{prop:threshold} holds, the two problems have the same optimal value and $(w^\circ,\tau^\circ)$ is also optimal for the penalized problem; and (iii) in that case every optimal solution of the penalized problem is optimal for the robust problem. The converse of (iii) is not claimed: an optimal solution of the robust problem at which the condition fails need not be optimal for the penalized problem.
\end{corollary}

Corollary~\ref{cor:threshold-opt} is a certificate checked after solving the program of Proposition~\ref{prop:lp}. The next result removes the dependence on the solution: it gives a radius, computed from the sample alone, below which the two problems coincide.

\begin{proposition}[A radius computable before solving]\label{prop:apriori}
Let the sample points lie in $\Xi$, let $j=\lfloor(1-\alpha)N\rfloor\ge1$, and let
\[
\bar\varepsilon=\frac jN\Big(1+\min_{n,i}\hat r_{n,i}\Big).
\]
If $\varepsilon\le\bar\varepsilon$, then $\min_\tau F(w,\tau)=\min_\tau F_{\mathrm{pen}}(w,\tau)$ for every $w\ge0$ with $w\ne0$, in particular for every feasible $w$. Consequently, the robust and penalized problems have the same optimal value and the same set of optimal portfolios.
\end{proposition}

Proposition~\ref{prop:apriori} equates the minima over $\tau$; $F(w,\cdot)$ and $F_{\mathrm{pen}}(w,\cdot)$ can still differ at a given $\tau$. Its proof also shows that, for $\varepsilon\le\bar\varepsilon$, placing $\tau$ outside the supremum in~\eqref{eq:dro-mean-cvar} loses nothing: the minimum over $\tau$ and the supremum over $\mathbb{Q}$ can be interchanged, so the robust objective equals the worst-case Mean--CVaR.

The radius $\bar\varepsilon$ is about $(1-\alpha)$ times one plus the worst return in the sample, so it is somewhat below $0.1$ when $\alpha=0.9$ and the sample contains large losses. Both proofs spend the transport budget on the tail scenarios in the coordinates of the largest positions, which is where the piecewise-affine structure of the Mean--CVaR loss enters. Three notions of equality are distinguished: Proposition~\ref{prop:threshold} gives equality of objective values for a fixed decision, Corollary~\ref{cor:threshold-opt} equality of optimal values and an inclusion between optimizer sets, and Proposition~\ref{prop:apriori} equality of optimal values and of the sets of optimal portfolios.

\begin{remark}[What the robustification does]\label{rem:what-dro-does}
When $\varepsilon\le\bar\varepsilon$, or when the condition of Proposition~\ref{prop:threshold} holds at a robust optimum, the Wasserstein Mean--CVaR problem with $\ell_1$ transport cost has the same optimal value as the empirical problem plus the penalty $\varepsilon\beta\max_iw_i$ on the largest position, a concentration penalty acting alongside the position bounds $\bar w_{i,t}$, consistent with the link between robustification and regularization in portfolio selection \citep{pflug2012,blanchet2022}. The finite-sample radius of \citet{mohajerinEsfahaniKuhn2018_wassersteinDRO} requires constants that are rarely available; in our experiments $\varepsilon$ is fixed in advance and reported with its implied penalty.
\end{remark}

All formal results were also verified numerically on random instances (the supplementary material).

\section{Data and experimental design}
\label{sec:data}

\subsection{Universe, returns, emissions, and revenue}

\paragraph{Universe and returns.} The universe is a fixed sample of 20 U.S.-listed electric and multi-utility holding companies (SEC standard industrial classification 4911 or 4931): AEE, AEP, CMS, D, DTE, DUK, ED, EIX, ES, ETR, IDA, LNT, NEE, OGE, PNW, POR, PPL, SO, WEC, and XEL. Each has complete monthly adjusted closing prices for 2015--2024, GHGRP-derived Scope~1 emissions for every reporting year 2015--2023, and annual revenue in SEC filings for the same years. The names were fixed before any portfolio result was computed; the sample is neither exhaustive nor representative of the sector, and requiring complete prices conditions it on survival. Monthly returns are computed from adjusted closing prices (Yahoo Finance) for January 2015 to December 2024.

\paragraph{Scope~1 emissions.} Facility emissions for reporting years 2015--2023 are the GHGRP rows of EPA's combined air-emissions file \citep{epaEchoDownloads}, summed over gases in tonnes of CO$_2$-equivalent; parent companies and ownership shares come from the GHGRP parent-company file \citep{epaGhgrpData}. The two are joined on the facility identifier and the reporting year. A hand-checked name map links 41 parent-name variants to the 20 issuers and covers 3,933 facility-years at 567 facilities. Eighty facility-years at ten natural-gas distribution facilities have no emission rows because they report as suppliers; they contribute zero, so methane from distribution systems is not covered.

\paragraph{Revenue.} Annual revenue is total operating revenue from the SEC's XBRL company facts \citep{secXbrlApi}, as first reported in the Form 10-K covering the fiscal year; its as-of date $a^{\mathrm{Rev}}_i$ is the filing date of that report, 36 to 60 days after fiscal year-end (median 53).

\paragraph{Availability rules.} Revenue inputs use first-reported values and filing dates. EPA publishes GHGRP data annually, typically in October of the following year \citep{epaGhgrpProgram,epaGhgrpScope}. Accordingly, reporting-year $y$ emissions and ownership data are admitted from 1 January of year $y+2$, using the retrieved historical data series. These inputs come from a single retrieved version of the GHGRP files, not from contemporaneous vintages, so they include any revisions made after first publication: the rule fixes when a reporting year enters the inputs, not which vintage of its values was public at the decision date. The supplementary material documents sources, versions, and processing.

\subsection{Attribution sensitivity, revisions, and coverage}
\label{sec:data-summary}

\paragraph{Attribution sensitivity.} Table~\ref{tab:data-summary} summarizes the emissions. Equity-share Scope~1 emissions range from 0.2 to 76.7~Mt CO$_2$e in 2023, and the 2023 intensity from 17 to 3,239~t per million U.S. dollars of revenue. The median gap between full-facility and equity-share totals is 12\% across issuers, but it exceeds 25\% for eight of the 20 and 100\% for three: PNW (114\%), IDA (183\%), and POR (194\%). The gap is large where linked facilities carry reported ownership shares well below 100\%, as jointly owned generating plants do. With $\lambda=0.5$, the box interval contains the full-facility coefficient for 672 of the 1,200 issuer-dates (56\%); with $\lambda=1$ it would contain it for 1,055, the exceptions being IDA and POR at every date and PNW at 25 dates, whose gaps exceed the cap $\bar\theta=1$.

\begin{table}[htbp]
\centering
\caption{Scope~1 emissions of the 20 utilities from GHGRP data. Facilities: largest number of linked facilities in any year 2015--2023. Emissions: equity-share totals, Mt CO$_2$e. Intensity: 2023 equity-share emissions per million U.S. dollars of first-reported 2023 revenue. Gap: median over 2015--2023 of the full-facility total relative to the equity-share total, minus one, in percent. AEP's values from 2019 follow EPA's attribution of the two OVEC plants; the backtest inputs apply AEP's 43.47\% share instead, which lowers its equity-share emissions by 9--12\% in 2019--2023 (Section~\ref{sec:data-summary}).}
\label{tab:data-summary}
\small
\begin{tabular}{llrrrrr}
\toprule
Issuer & Ticker & Facilities & 2015 & 2023 & Intensity & Gap (\%) \\
\midrule
Southern Company & SO & 63 & 104.2 & 76.7 & 3,038 & 13 \\
American Electric Power & AEP & 42 & 101.2 & 49.0 & 2,580 & 16 \\
Duke Energy & DUK & 49 & 99.0 & 72.8 & 2,504 & 2 \\
Xcel Energy & XEL & 39 & 52.2 & 36.6 & 2,575 & 26 \\
NextEra Energy & NEE & 31 & 48.8 & 42.9 & 1,525 & 34 \\
Dominion Energy & D & 71 & 37.2 & 29.5 & 2,052 & 2 \\
DTE Energy & DTE & 32 & 36.3 & 23.6 & 1,849 & 5 \\
PPL & PPL & 11 & 33.2 & 26.9 & 3,239 & 0 \\
Entergy & ETR & 33 & 32.0 & 38.2 & 3,147 & 36 \\
WEC Energy & WEC & 27 & 31.7 & 20.0 & 2,251 & 30 \\
Ameren & AEE & 15 & 28.5 & 19.8 & 2,639 & 0 \\
CMS Energy & CMS & 16 & 21.9 & 17.3 & 2,312 & 5 \\
Alliant Energy & LNT & 21 & 16.3 & 13.0 & 3,234 & 80 \\
Pinnacle West & PNW & 11 & 15.3 & 10.5 & 2,246 & 114 \\
OGE Energy & OGE & 10 & 14.9 & 7.8 & 2,922 & 11 \\
Portland General Electric & POR & 11 & 6.4 & 6.3 & 2,139 & 194 \\
IDACORP & IDA & 7 & 6.2 & 5.0 & 2,805 & 183 \\
Consolidated Edison & ED & 9 & 3.1 & 2.7 & 184 & 0 \\
Edison International & EIX & 4 & 2.4 & 1.1 & 67 & 1 \\
Eversource & ES & 8 & 1.8 & 0.2 & 17 & 0 \\
\bottomrule
\end{tabular}
\end{table}

\paragraph{Revisions, joint ownership, and corroboration.} Comparing first-reported revenue with the latest value reported under the same XBRL element, 15 of the 180 issuer-years (8\%) were later revised by more than 1\%, and 6 by more than 10\%, four at Dominion Energy and two at PPL, so an intensity computed with current revenue differs from the one available at the time. EPA's parent-company data attribute the two OVEC plants entirely to AEP from reporting year 2019. AEP's annual reports state its 43.47\% share of OVEC for every year from 2019, each filed before the emissions data of that year are admitted, the first with the Form 10-K for 2019 (filed 20 February 2020). The inputs therefore apply the 43.47\% share to reporting years 2019--2023 at every decision date at which these years are used, which lowers AEP's equity-share emissions by 9--12\% and changes its coefficient relative to EPA's attribution at the 47 decision dates from January 2021 onward. As a candidate source of issuer-level reference values we compared GHGRP and EPA Clean Air Markets data \citep{epaCampd} for 9,366 facility-year pairs: the two agree almost exactly where both derive from the same continuous-monitoring data, and otherwise differ by more than 5\% in 15\% of pairs (the supplementary material). The attribution component of the half-width can therefore be computed issuer by issuer, whereas the measurement component cannot be estimated from these sources. Every issuer-year that rests on GHGRP alone is a reconstructed record with a stated equity-share boundary, hence Tier~3 unless a Tier~4 condition holds.

\subsection{Documentary pilot}
\label{sec:pilot}

The pilot applies the deterministic tier rule to manually coded corporate disclosures. We built records for reporting year 2023 for five issuers, NextEra Energy (NEE), Duke Energy (DUK), Southern Company (SO), American Electric Power (AEP), and Dominion Energy (D), chosen to include the four largest emitters in Table~\ref{tab:data-summary} and a range of disclosure practices. Each field was coded from a verbatim evidence span located on the cited page; a record is built for each document that changes a field and is dated by the as-of rule of Section~\ref{sec:cer}. Coding required interpretive choices, for example on linkage, declared assurance, and component sums; these choices and the record-by-record evidence are given in the supplementary material. The pilot enters no backtest result.

\begin{table}[htbp]
\centering
\caption{Documentary pilot: Scope~1 records for reporting year 2023, one row per record version. $E$: reported Scope~1, Mt CO$_2$e. $B$: consolidation approach stated in the source (eq.: equity share; fin.: financial control; own.: ownership share of generating assets; ---: not stated). $A$: external assurance (lim.: limited; reas.: reasonable). $L$: linkage. $a_i$: as-of date; a documentary proxy except for DUK, whose report states its publication date. $\psi$: corroboration ratio against the GHGRP equity-share roll-up where boundaries are comparable, entering the rule from 1 January 2025. Tiers at 31 December 2024 and 2025 with $L_{\max}=24$ months, and at 31 December 2025 with $L_{\max}=18$ months}
\label{tab:pilot}
\footnotesize
\setlength{\tabcolsep}{3.5pt}
\begin{tabular}{lrlllcrcccc}
\toprule
 & & & & & & & \multicolumn{3}{c}{Tier} \\
\cmidrule(lr){8-10}
Record & $E$ & $B$ & $A$ & $L$ & $a_i$ & $\psi$ & 12/2024 & 12/2025 & 12/2025, 18m \\
\midrule
NEE & 42.28 & fin. & lim. & weak & 2024-11-12 & n/a & 2 & 2 & 4 \\
SO & 79.26 & eq. & lim. & strong & 2024-08-23 & 0.968 & 2 & 1 & 4 \\
D, report & 29.5$^{a}$ & --- & unknown & weak & 2024-09-24 & n/a & 2 & 2 & 4 \\
D, CDP & 29.52 & eq. & reas.$^{b}$ & weak & 2025-04-16 & 1.000 & 4 & 1 & 4 \\
AEP, EEI & 44.5$^{c}$ & --- & none & strong & 2024-06-07 & n/a & 2 & 2 & 4 \\
AEP, report & 43.35 & --- & none & strong & 2024-09-27 & n/a & 2 & 2 & 4 \\
AEP, CDP & 43.35 & eq. & none & strong & 2025-11-18 & 1.130 & 4 & 4 & 4 \\
AEP, CDP$^{d}$ & 43.35 & eq. & none & strong & 2025-11-18 & 0.997 & 4 & 2 & 4 \\
DUK & 73.60$^{e}$ & own. & none & weak & 2024-04-24 & n/a & 3 & 3 & 4 \\
\bottomrule
\end{tabular}

\smallskip
\parbox{0.97\textwidth}{\scriptsize $^{a}$Rounded value shown in a chart. $^{b}$Declared by the issuer in its CDP response; the provider's statement was not inspected. $^{c}$Described by the issuer as an estimate. $^{d}$Boundary reconciled: the two OVEC plants counted at AEP's 43.47\% ownership share instead of EPA's 100\% attribution. $^{e}$Provisional reconstruction: sum of separately reported components; no issuer-level total is stated.}
\end{table}

All four tiers occur, and each assignment can be traced to a specific item of evidence (Table~\ref{tab:pilot}). Southern Company moves from Tier~2 to Tier~1 once GHGRP corroboration becomes available ($\psi=0.968$), and only because its facilities are linked through a complete identifier chain; with weak linkage it would remain in Tier~2. Dominion reaches Tier~1 through its CDP response, which adds a stated boundary and reasonable assurance to the figure in its sustainability report. AEP's equity-share figure conflicts with the GHGRP roll-up under EPA's attribution of the OVEC plants ($\psi=1.130$, Tier~4) and is consistent once the plants are counted at AEP's 43.47\% share ($\psi=0.997$, Tier~2); AEP's two earlier figures, about 44.5 and 43.35~Mt, differ by 2.6\%, but their order of publication is not established. Duke's ownership-share figure is a sum of separately reported components and hence a provisional Tier~3 reconstruction, and NextEra's financial-control figure cannot be reproduced from GHGRP ownership data, so $\psi$ is undefined and the record is Tier~2. With $L_{\max}=18$ months every 2023 record is inadmissible at the end of 2025. Under $L_{\max}=24$ months all historical GHGRP-based records are Tier~3, so the reliability-dependent sets are examined in a semi-synthetic design.

\subsection{Experimental design}
\label{sec:design}

\paragraph{Evidence.} Real-data experiments use observed returns and GHGRP-based coefficients. All historical records are Tier~3 and all 20 issuers are admissible at every decision date; the half-widths are nonetheless heterogeneous, ranging from 0.10 to 1.00 with 17 to 19 distinct values at each date. Semi-synthetic experiments vary the tier labels and the quality of the tier signal under control. Compliance is assessed against full-facility attribution (real data) or simulated reference values (semi-synthetic).

\paragraph{Protocol.} Decisions are taken at the 60 month-ends from December 2019 to November 2024, each portfolio being held over the following month (out-of-sample months January 2020 to December 2024), with a rolling window of up to 60 monthly returns (59 at the first date) and only inputs admissible at the decision date. Carbon compliance is evaluated on the post-trade weights chosen at each decision date, with the coefficients admissible at that date. The settings, fixed before any experiment was run, are $\gamma=0.30$ relative to the equal-weight benchmark over admissible issuers, $\bar w_{i,t}=0.25$, $L_{\max}=24$ months, the half-widths~\eqref{eq:theta-policy}, $\rho=1$, $\alpha=0.90$ (six tail scenarios in a 60-month window), $\varepsilon=0.02$, $\Gamma_t=\min\{m_t,\sqrt{2n_u\ln 20}\}$ (the level at which the bound of \citet{bertsimasSim2004} equals 5\% under independence, about 11 for $n_u=20$), and a turnover budget $\kappa=0.5$ from the second rebalancing on. Pre-trade weights are drift-adjusted, proportional costs of 10 basis points of traded value apply to every method and to the benchmark, and the first portfolio is built from cash. An infeasible problem would be recorded and re-solved without the turnover limit, never with a relaxed cap; this did not occur.

\paragraph{Experiments.} (E1) Nominal, box, and budgeted carbon constraints combined with empirical and Wasserstein Mean--CVaR, a reference without carbon constraint, and three sensitivity cases: the budgeted constraint with $\Gamma=5$, uncapped half-widths ($\bar\theta=\infty$), and the box constraint with attribution weight $\lambda\in\{0,1\}$. Two benchmarks separate the attribution information from conservatism. The \emph{uniform tightening} applies to every issuer the half-width $\theta^{\mathrm{u}}_t=\sum_ib_{i,t}\hat c_{i,t}\theta_{i,t}/\sum_ib_{i,t}\hat c_{i,t}$, so that it tightens the benchmark's WACI by as much as the box does; it is equivalent to a nominal cap $C^{\max}_t/(1+\theta^{\mathrm{u}}_t)$. The \emph{full-facility cap} imposes $\sum_iw_i\hat c_{i,t}(1+g_{i,t})\le C^{\max}_t$, the more pessimistic of the two conventions. The \emph{ex-ante price} of a constraint at date $t$ is its optimal single-period objective, solved without turnover constraint so that all constraints share the same inputs and starting point, minus that of the nominal constraint; unlike realized returns, it does not depend on the return path. (E2) Tier-aware versus uniform half-widths under five scenarios for the quality of the tier signal, with the empirical Mean--CVaR problem and the box constraint. (E3) A sweep of $\varepsilon$ across the threshold of Proposition~\ref{prop:threshold}, solving at each date, without turnover constraint, the program of Proposition~\ref{prop:lp} and the penalized problem of Corollary~\ref{cor:reg}.

\paragraph{Tiers and scenarios in E2.} In each replication every issuer receives a tier label from $\{1,2,3\}$ independently, with assignment probabilities $(\pi_1,\pi_2,\pi_3)\in\{(\tfrac13,\tfrac13,\tfrac13),(0.5,0.3,0.2),(0.2,0.3,0.5)\}$, so realized proportions vary across replications; the label is kept for the whole period and is what the optimizer uses. Each mix has 200 replications with fixed seeds. Simulated reference values are $c^{\mathrm{ref}}_{i,t}=\hat c_{i,t}(1+u_{i,y})$, with errors per issuer and reporting year $u=\sigma_kZ+\mathbb{1}\{k=3\}\,g\,V$, where $k$ is the \emph{generating} tier, $Z$ is standard normal, $V$ is uniform on $[0,1]$ (the reference boundary lies anywhere between the two attribution conventions), and $(\sigma_1,\sigma_2,\sigma_3)=(0,0.05,0.10)$. The scenarios differ in how the generating tier relates to the label: equal to it (S1, \emph{correct}); drawn independently of it with the same probabilities (S2, \emph{random}); reversed, $k=4-\text{label}$ (S3, \emph{reversed}); changed with probability 0.30 for each issuer to one of the other two tiers with equal probability (S4, \emph{perturbed}); or equal to it, with $Z$ and $V$ generated from a one-factor Gaussian model with latent correlation 0.5 within each year, $V$ through a Gaussian copula (S5, \emph{correlated}). The measure is the share of the 60 decision dates at which the portfolio WACI on simulated reference values exceeds the cap.

\paragraph{Matched conservatism.} Tier-aware sets can look better than uniform ones simply because they are less conservative, so they are compared with a uniform half-width $\theta^{\mathrm{u}}$, applied to every issuer, at matched conservatism. Uniform sets were solved on a grid of ten half-widths from 0 to 1, and the violation frequency of the matched uniform set is interpolated linearly between the two neighbouring grid points, not obtained by solving at the matched half-width. \emph{Matching at optimized weights} equates the mean over dates of the portfolio-weighted half-width $\sum_iw_i\hat c_i\theta_i/\sum_iw_i\hat c_i$ at the tier-aware optimum. \emph{Retrospective benchmark-weighted matching} uses the benchmark weights instead, $\theta^{\mathrm{bw}}=\frac1T\sum_t\sum_ib_{i,t}\hat c_{i,t}\theta_{i,t}/\sum_ib_{i,t}\hat c_{i,t}$; it averages over the evaluation period but does not depend on either optimized portfolio. Matching on tracking error was also specified, but the implemented interpolation procedure requires tracking error to be monotone along the uniform grid, which it was not on the evaluated grid (5.1\% to 5.6\% without a monotone pattern); the procedure therefore returned no matched level, which does not show that no tracking-error match exists.

\section{Computational results}
\label{sec:results}

\paragraph{Admissibility.} Under $L_{\max}=24$ months all 20 issuers are admissible at all 60 decision dates. With $L_{\max}=18$ months no issuer is admissible at 30 of the 60 dates, every July to December, because the GHGRP availability rule leaves records 12 to 24 months old; the 18-month policy therefore cannot support a full-period backtest with these data.

\subsection{E1: attribution-informed robust carbon constraints}
\label{sec:e1}

\begin{figure}[htbp]
\centering
\includegraphics[width=\textwidth]{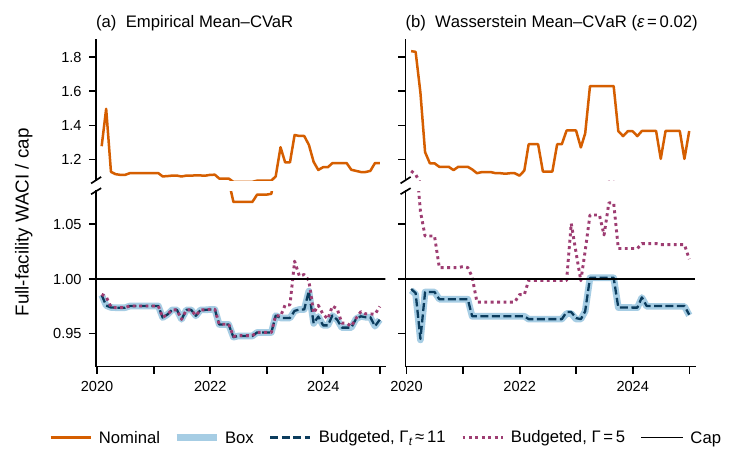}
\caption{E1: ratio of portfolio WACI computed with full-facility emissions to the cap in each of the 60 out-of-sample months, by carbon constraint, for (a) empirical and (b) Wasserstein ($\varepsilon=0.02$) Mean--CVaR. Values above 1 (black line) are months in which the cap is exceeded; the vertical axis is broken at 1.08. With empirical Mean--CVaR the box and budgeted ($\Gamma_t\approx11$) portfolios coincide}
\label{fig:e1}
\end{figure}

The nominal portfolios meet the cap with equality on nominal coefficients but exceed it in all 60 months when their WACI is recomputed with full-facility emissions, on average by 15\% with empirical and 30\% with Wasserstein Mean--CVaR (Table~\ref{tab:e1}, Fig.~\ref{fig:e1}). Part of this is mechanical: a portfolio at the cap exceeds it under any convention whose coefficients are no lower for every held issuer and higher for at least one, and full-facility coefficients are never lower. The cap also depends on the convention, since the full-facility WACI of the benchmark is 1.35 to 1.47 times its equity-share WACI. Against a cap re-based on full-facility benchmark coefficients ($\mathrm{FF}{>}\mathrm{cap}_{\mathrm{FF}}$ in Table~\ref{tab:e1}), the nominal portfolio exceeds the cap in 1 month (by 2.3\%) with empirical and in 25 months (by up to 25\%) with Wasserstein Mean--CVaR, and the reference portfolio without a carbon constraint in 51 months. With the box constraint, full-facility WACI stays below the original cap in every month with empirical Mean--CVaR and exceeds it in 6 of 60 months with Wasserstein Mean--CVaR, by at most 0.09\%; it stays below the re-based cap in every month with both. Because the same attribution sensitivity informs the half-width, this is a consistency check of the construction, and the full-facility total is an alternative attribution of the same facilities rather than a measurement of the issuers' emissions. No problem was infeasible, and the largest drift-induced excess $e_t$, 0.031, satisfies the condition of Lemma~\ref{lem:turnover}.

The benchmarks show that the attribution information, not conservatism alone, produces this compliance. The uniform tightening, with a mean half-width of 0.30, is stricter on nominal coefficients than the box (WACI/cap 0.77 against 0.86) but exceeds the original cap under full-facility attribution in 7 months with empirical and 23 months with Wasserstein Mean--CVaR, by up to 18\% and 20\%, and its ex-ante price is higher (Table~\ref{tab:e1}). The full-facility cap meets the original cap under full-facility attribution in every month by construction and has a lower ex-ante price than the box: 0.15 against 0.21 percentage points of the monthly objective with empirical, and 0.43 against 0.54 with Wasserstein Mean--CVaR. The difference reflects the measurement allowance $\theta^{\mathrm{meas}}_3=0.10$ that the box adds for every issuer and that full-facility attribution cannot test. The nominal cap itself raises the optimal objective by 0.40 (empirical) and 0.80 (Wasserstein) percentage points relative to no carbon constraint; the box adds 0.21 and 0.54 points, 4\% and 6\% of the nominal objective, and the price is positive at every date.

The attribution weight $\lambda$ sets the trade-off between compliance and price (the supplementary material). With $\lambda=0$ the half-width reduces to the measurement allowance of 0.10, which contains the full-facility coefficient at 552 of the 1,200 issuer-dates; full-facility WACI then exceeds the original cap in 52 (empirical) and 60 (Wasserstein) months, by up to 30\% and 63\%, at an ex-ante price of 0.13 and 0.30 percentage points. With $\lambda=1$, which contains the coefficient at 1,055 issuer-dates, full-facility WACI stays below the original cap in every month, at a price of 0.27 and 0.71 points, 5\% and 8\% of the nominal objective, against 0.21 and 0.54 with $\lambda=0.5$.

Return and risk are reported descriptively over one five-year period of 60 monthly observations. With empirical Mean--CVaR the box constraint is accompanied by a lower arithmetic annualized return (3.96\% against 4.52\%), with volatility (19.00\% against 19.10\%) and tracking error (5.14\% against 5.18\%) almost unchanged. With Wasserstein Mean--CVaR it is accompanied by a higher return (4.83\% against 3.73\%), a lower CVaR (8.76\% against 9.14\%), and a higher tracking error (3.30\% against 2.63\%). The full-facility cap earned 4.12\% and 5.15\%, and the uniform tightening 3.17\% and 4.46\%. All carbon-constrained portfolios earned less than the equal-weight benchmark (5.98\%), in line with the strong out-of-sample record of naive diversification \citep{demiguel2009}. No differences in returns or Sharpe ratios were tested, for example with the procedure of \citet{ledoitWolf2008}, and none is claimed.

With empirical Mean--CVaR the budgeted and box portfolios coincide. With Wasserstein Mean--CVaR their performance agrees to the precision of Table~\ref{tab:e1}, but the portfolios differ: the box portfolios hold 5 to 9 issuers, fewer than $\Gamma_t\approx11$, so their budgeted worst case equals their box worst case, whereas the budgeted problem also admits, and selects, portfolios with 8 to 16 positions above $10^{-6}$, some of them very small (the supplementary material). A smaller budget, $\Gamma=5$, gives an intermediate constraint: full-facility WACI exceeds the cap in 3 (empirical) and 39 (Wasserstein) months. Removing the cap $\bar\theta$ on the half-widths changes the portfolios negligibly, with a largest weight difference of $1.1\times10^{-5}$ (the supplementary material).

\begin{table}[htbp]
\centering
\caption{E1: out-of-sample results by carbon constraint and Mean--CVaR model (Emp.: empirical; Wass.: Wasserstein, $\varepsilon=0.02$), January 2020 -- December 2024 (60 months), net of costs. Arith.: arithmetic annualized return, $12\times$ the mean monthly return; Comp.: compound annualized return, $\prod_s(1+r_s)^{12/60}-1$; Vol.: annualized volatility; CVaR: mean of the six worst monthly returns, as a loss; MDD: maximum drawdown; TE: annualized tracking error against the equal-weight benchmark; Turn.: mean monthly $\|w_t-w^{\mathrm{pre}}_t\|_1$ after the first rebalancing; Hold.: mean number of positions with weight above $10^{-6}$; WACI/cap: mean ratio of nominal WACI to the cap; FF${>}$cap: months in which WACI computed with full-facility emissions exceeds the cap; FF${>}$cap$_{\mathrm{FF}}$: months in which it exceeds the cap re-based on full-facility benchmark coefficients, $(1-\gamma)$ times the full-facility WACI of the benchmark; Price: ex-ante price of robustness, the mean over dates of the optimal single-period objective minus that under the nominal constraint, in percentage points of the monthly Mean--CVaR objective. Uniform tightening and Full-facility cap: benchmarks of Section~\ref{sec:design}. Budgeted: baseline rule $\Gamma_t\approx11$ or sensitivity case $\Gamma=5$.}
\label{tab:e1}
\footnotesize
\setlength{\tabcolsep}{3pt}
\begin{tabular}{llrrrrrr}
\toprule
\multicolumn{8}{l}{\emph{Panel A. Return and risk}} \\
\addlinespace[2pt]
Carbon constraint & Model & Arith.\ (\%) & Comp.\ (\%) & Vol.\ (\%) & CVaR (\%) & MDD (\%) & TE (\%) \\
\midrule
None (reference) & Emp. & 5.52 & 3.87 & 18.73 & 8.02 & 20.74 & 5.31 \\
\addlinespace[2pt]
Nominal & Emp. & 4.52 & 2.77 & 19.10 & 8.53 & 21.48 & 5.18 \\
 & Wass. & 3.73 & 2.03 & 18.63 & 9.14 & 21.88 & 2.63 \\
\addlinespace[2pt]
Box & Emp. & 3.96 & 2.20 & 19.00 & 8.63 & 21.60 & 5.14 \\
 & Wass. & 4.83 & 3.18 & 18.55 & 8.76 & 22.41 & 3.30 \\
\addlinespace[2pt]
Budgeted, $\Gamma_t\approx11$ & Emp. & 3.96 & 2.20 & 19.00 & 8.63 & 21.60 & 5.14 \\
 & Wass. & 4.83 & 3.18 & 18.55 & 8.76 & 22.41 & 3.30 \\
\addlinespace[2pt]
Budgeted, $\Gamma=5$ & Emp. & 3.90 & 2.15 & 18.95 & 8.59 & 21.72 & 5.10 \\
 & Wass. & 4.89 & 3.23 & 18.59 & 8.81 & 21.29 & 2.98 \\
\addlinespace[2pt]
Uniform tightening & Emp. & 3.17 & 1.36 & 19.22 & 8.96 & 22.80 & 5.15 \\
 & Wass. & 4.46 & 2.78 & 18.60 & 9.06 & 20.78 & 3.26 \\
\addlinespace[2pt]
Full-facility cap & Emp. & 4.12 & 2.37 & 19.04 & 8.55 & 21.75 & 4.92 \\
 & Wass. & 5.15 & 3.50 & 18.58 & 8.75 & 21.23 & 3.15 \\
\addlinespace[2pt]
Equal-weight benchmark &  & 5.98 & 4.31 & 18.86 & 9.10 & 19.88 & -- \\
\midrule
\multicolumn{8}{l}{\emph{Panel B. Implementation and carbon}} \\
\addlinespace[2pt]
Carbon constraint & Model & Turn. & Hold. & WACI/cap & FF${>}$cap & FF${>}$cap$_{\mathrm{FF}}$ & Price \\
\midrule
None (reference) & Emp. & 0.10 & 5.2 & 1.43 & 60 & 51 & $-0.40$ \\
\addlinespace[2pt]
Nominal & Emp. & 0.20 & 6.1 & 1.00 & 60 & 1 & 0.00 \\
 & Wass. & 0.12 & 10.7 & 1.00 & 60 & 25 & 0.00 \\
\addlinespace[2pt]
Box & Emp. & 0.21 & 5.9 & 0.86 & 0 & 0 & 0.21 \\
 & Wass. & 0.06 & 8.9 & 0.85 & 6 & 0 & 0.54 \\
\addlinespace[2pt]
Budgeted, $\Gamma_t\approx11$ & Emp. & 0.21 & 5.9 & 0.86 & 0 & 0 & 0.21 \\
 & Wass. & 0.06 & 10.2 & 0.85 & 6 & 0 & 0.54 \\
\addlinespace[2pt]
Budgeted, $\Gamma=5$ & Emp. & 0.22 & 7.1 & 0.86 & 3 & 0 & 0.21 \\
 & Wass. & 0.06 & 10.8 & 0.88 & 39 & 0 & 0.46 \\
\addlinespace[2pt]
Uniform tightening & Emp. & 0.22 & 6.0 & 0.77 & 7 & 0 & 0.35 \\
 & Wass. & 0.05 & 8.4 & 0.77 & 23 & 0 & 0.82 \\
\addlinespace[2pt]
Full-facility cap & Emp. & 0.21 & 6.0 & 0.91 & 0 & 0 & 0.15 \\
 & Wass. & 0.08 & 9.4 & 0.90 & 0 & 0 & 0.43 \\
\addlinespace[2pt]
Equal-weight benchmark &  & 0.02 & 20.0 & 1.43 & 60 & 60 & -- \\
\bottomrule
\end{tabular}
\end{table}

\subsection{E2: reliability-dependent versus uniform uncertainty sets}
\label{sec:e2}

\begin{figure}[htbp]
\centering
\includegraphics[width=\textwidth]{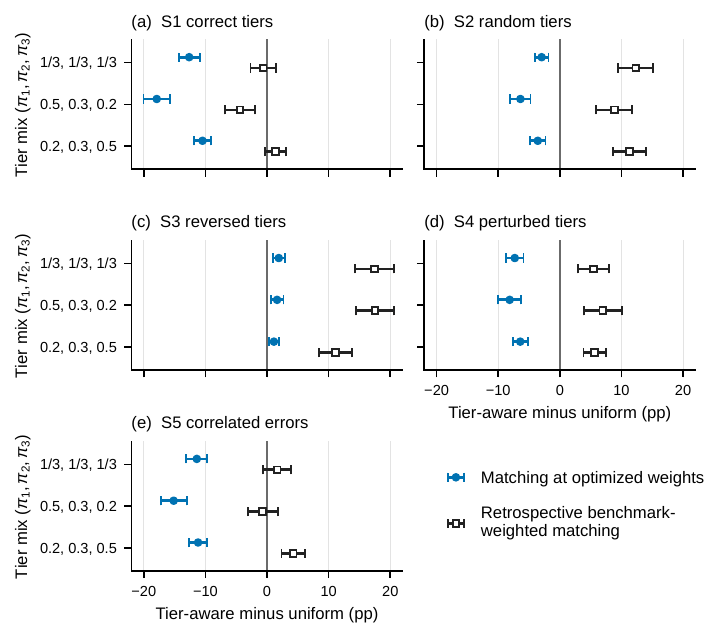}
\caption{E2: mean paired difference in the share of decision dates with a cap violation on simulated reference values, tier-aware minus uniform half-widths (percentage points; negative values favour tier-aware sets), by scenario (panels a--e) and tier mix, under matching at optimized weights and retrospective benchmark-weighted matching. Bars: 95\% $t$ intervals over 200 paired replications. Scenarios as in Table~\ref{tab:e2}; S4: generating tiers changed with probability 0.30.}
\label{fig:e2}
\end{figure}

The relative effectiveness of reliability-dependent uncertainty sets is sensitive to how conservatism is matched (Tables~\ref{tab:e2} and~\ref{tab:e2-bw}, Fig.~\ref{fig:e2}). Under matching at optimized weights, tier-aware sets reduce the frequency of cap violations on simulated reference values by 10 to 18 percentage points when the tiers are correct (S1), and are not worse in 91--92\% of replications; with generating tiers changed with probability 0.30 (S4) the reduction is 6 to 8 points, with correlated errors (S5) it is close to that in S1, and with reversed tiers (S3) tier-aware sets are worse by 1 to 2 points. The same matching, however, also favours tier-aware sets by 3.0 to 6.4 points when the tiers carry no information (S2), so the S1 advantage under this matching is sensitive to the matching criterion.

Retrospective benchmark-weighted matching removes the dependence of the matching level on the optimized portfolio weights, providing a complementary basis for assessing reliability-dependent uncertainty sets. The matched uniform half-width is larger (0.07 to 0.16 instead of 0.04 to 0.09), with almost the same tracking error (5.1\% against 5.2\%). With correct tiers the mean difference is not distinguishable from zero for two of the three mixes ($-0.6$ and $+1.3$ points, 95\% confidence intervals $[-2.7,1.4]$ and $[-0.3,3.0]$) and favours tier-aware sets for the mix with most Tier~1 issuers ($-4.4$ points, $[-6.8,-1.9]$); with uninformative, reversed, or perturbed tiers (S2--S4) tier-aware sets are worse by 5 to 18 points, and with correlated errors the differences range from $-0.7$ to $+4.2$ points. Under both matchings the 2.5th--97.5th percentile range across replications contains zero in every scenario, so the outcome for a single assignment of tiers is uncertain. Under benchmark-weighted matching, a reduction distinguishable from zero thus appears only with correct tiers and for one of the three mixes, and its size is sensitive to the matching basis, from 10 to 18 points at optimized weights to between $-4.4$ and $+1.3$ points under benchmark-weighted matching. This finding refers to the semi-synthetic design, with its error model, tier mixes, and matching rules.

\begin{table}[htbp]
\centering
\caption{E2, matching at optimized weights: share of the 60 decision dates at which the portfolio WACI on simulated reference values exceeds the cap, tier-aware versus uniform half-widths at matched mean portfolio-weighted half-width $\theta^{\star}$; mean over 200 replications per tier mix. Diff.: tier-aware minus uniform, in percentage points; Range: 2.5th--97.5th percentile of the difference across replications; Not worse: share of replications with Diff.\ $\le0$. Scenarios: S1, generating tier equal to the label; S2, generating tier independent of the label; S3, reversed; S4, generating tiers changed with probability 0.30; S5, errors with a common within-year factor (Section~\ref{sec:design}).}
\label{tab:e2}
\footnotesize
\setlength{\tabcolsep}{5pt}
\begin{tabular}{lrrrrr}
\toprule
 & \multicolumn{2}{c}{Violation frequency (\%)} & & & \\
\cmidrule(lr){2-3}
Scenario & Tier-aware & Uniform & Diff.\ (pp) & Range (pp) & Not worse \\
\midrule
\multicolumn{6}{l}{Tier mix (1/3, 1/3, 1/3), \quad $\theta^{\star}=0.064$} \\
\quad S1 correct & 9.7 & 22.3 & $-12.6$ & [$-42.3$, 5.2] & 0.92 \\
\quad S2 random & 23.6 & 26.6 & $-3.0$ & [$-22.4$, 10.2] & 0.68 \\
\quad S3 reversed & 28.1 & 26.2 & 1.9 & [$-13.1$, 16.9] & 0.44 \\
\quad S4 perturbed & 14.8 & 22.2 & $-7.3$ & [$-30.4$, 10.6] & 0.80 \\
\quad S5 correlated & 13.3 & 24.7 & $-11.4$ & [$-37.6$, 8.4] & 0.91 \\
\addlinespace[3pt]
\multicolumn{6}{l}{Tier mix (0.5, 0.3, 0.2), \quad $\theta^{\star}=0.038$} \\
\quad S1 correct & 8.6 & 26.5 & $-17.9$ & [$-53.3$, 4.3] & 0.92 \\
\quad S2 random & 23.8 & 30.2 & $-6.4$ & [$-33.9$, 13.4] & 0.77 \\
\quad S3 reversed & 50.6 & 48.9 & 1.6 & [$-12.5$, 15.8] & 0.42 \\
\quad S4 perturbed & 23.9 & 32.0 & $-8.1$ & [$-36.5$, 15.3] & 0.73 \\
\quad S5 correlated & 13.5 & 28.6 & $-15.2$ & [$-52.1$, 8.6] & 0.87 \\
\addlinespace[3pt]
\multicolumn{6}{l}{Tier mix (0.2, 0.3, 0.5), \quad $\theta^{\star}=0.087$} \\
\quad S1 correct & 7.2 & 17.7 & $-10.5$ & [$-31.8$, 3.5] & 0.91 \\
\quad S2 random & 18.7 & 22.2 & $-3.6$ & [$-24.2$, 12.8] & 0.72 \\
\quad S3 reversed & 13.9 & 12.7 & 1.1 & [$-10.0$, 16.9] & 0.59 \\
\quad S4 perturbed & 10.6 & 17.0 & $-6.4$ & [$-31.8$, 7.0] & 0.85 \\
\quad S5 correlated & 13.4 & 24.6 & $-11.2$ & [$-33.8$, 6.0] & 0.90 \\
\bottomrule
\end{tabular}
\end{table}

\begin{table}[htbp]
\centering
\caption{E2, both matchings: mean paired difference in violation frequency (tier-aware minus uniform, percentage points) with 95\% confidence intervals ($t$ interval over 200 paired replications), under matching at optimized weights ($\theta^{\star}$, Table~\ref{tab:e2}) and under retrospective benchmark-weighted matching ($\theta^{\mathrm{bw}}$). Uniform: violation frequency of the uniform half-width matched by $\theta^{\mathrm{bw}}$ (\%); Range: 2.5th--97.5th percentile across replications; Not worse: share of replications with a difference $\le0$. All compliance figures refer to simulated reference values. Scenarios as in Table~\ref{tab:e2}.}
\label{tab:e2-bw}
\footnotesize
\setlength{\tabcolsep}{4pt}
\begin{tabular}{lrrrrr}
\toprule
 & Optimized weights & \multicolumn{4}{c}{Retrospective benchmark-weighted matching} \\
\cmidrule(lr){2-2}\cmidrule(lr){3-6}
Scenario & Diff.\ [95\% CI] & Uniform (\%) & Diff.\ [95\% CI] & Range & Not worse \\
\midrule
\multicolumn{6}{l}{Tier mix (1/3, 1/3, 1/3), \quad $\theta^{\mathrm{bw}}=0.114$} \\
\quad S1 correct & $-12.6$ [$-14.3$, $-10.9$] & 10.3 & $-0.6$ [$-2.7$, 1.4] & [$-35.4$, 26.3] & 0.59 \\
\quad S2 random & $-3.0$ [$-4.1$, $-1.8$] & 11.3 & 12.3 [9.5, 15.2] & [$-17.5$, 61.3] & 0.40 \\
\quad S3 reversed & 1.9 [0.9, 2.9] & 10.7 & 17.4 [14.3, 20.6] & [$-6.9$, 71.7] & 0.28 \\
\quad S4 perturbed & $-7.3$ [$-8.7$, $-5.9$] & 9.4 & 5.5 [2.9, 8.0] & [$-28.6$, 57.9] & 0.47 \\
\quad S5 correlated & $-11.4$ [$-13.1$, $-9.7$] & 11.7 & 1.6 [$-0.6$, 3.9] & [$-35.3$, 35.1] & 0.54 \\
\addlinespace[3pt]
\multicolumn{6}{l}{Tier mix (0.5, 0.3, 0.2), \quad $\theta^{\mathrm{bw}}=0.071$} \\
\quad S1 correct & $-17.9$ [$-20.1$, $-15.7$] & 13.0 & $-4.4$ [$-6.8$, $-1.9$] & [$-46.5$, 33.4] & 0.69 \\
\quad S2 random & $-6.4$ [$-8.0$, $-4.8$] & 14.9 & 8.8 [5.9, 11.8] & [$-25.3$, 60.1] & 0.43 \\
\quad S3 reversed & 1.6 [0.6, 2.7] & 33.0 & 17.5 [14.5, 20.5] & [$-16.9$, 67.5] & 0.23 \\
\quad S4 perturbed & $-8.1$ [$-10.0$, $-6.3$] & 16.9 & 7.0 [3.9, 10.1] & [$-35.7$, 58.9] & 0.46 \\
\quad S5 correlated & $-15.2$ [$-17.3$, $-13.0$] & 14.2 & $-0.7$ [$-3.2$, 1.7] & [$-41.7$, 31.7] & 0.57 \\
\addlinespace[3pt]
\multicolumn{6}{l}{Tier mix (0.2, 0.3, 0.5), \quad $\theta^{\mathrm{bw}}=0.159$} \\
\quad S1 correct & $-10.5$ [$-11.8$, $-9.1$] & 5.9 & 1.3 [$-0.3$, 3.0] & [$-24.7$, 25.5] & 0.60 \\
\quad S2 random & $-3.6$ [$-4.8$, $-2.3$] & 7.4 & 11.3 [8.6, 14.0] & [$-18.9$, 54.6] & 0.38 \\
\quad S3 reversed & 1.1 [0.3, 2.0] & 2.8 & 11.1 [8.4, 13.8] & [$-3.0$, 61.9] & 0.46 \\
\quad S4 perturbed & $-6.4$ [$-7.7$, $-5.2$] & 4.9 & 5.7 [3.8, 7.5] & [$-12.7$, 43.9] & 0.51 \\
\quad S5 correlated & $-11.2$ [$-12.7$, $-9.7$] & 9.2 & 4.2 [2.4, 6.1] & [$-20.0$, 35.5] & 0.47 \\
\bottomrule
\end{tabular}
\end{table}

\subsection{E3: the support condition}
\label{sec:e3}

\begin{figure}[htbp]
\centering
\includegraphics[width=0.68\textwidth]{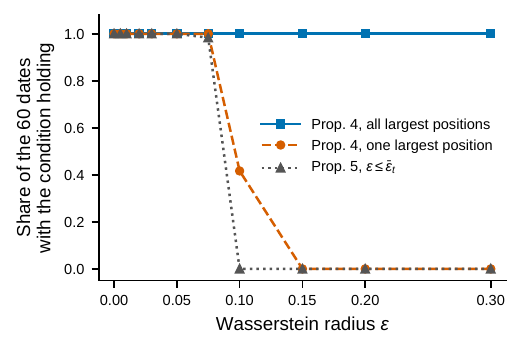}
\caption{E3: share of the 60 decision dates at which the condition of Proposition~\ref{prop:threshold} holds at the robust optimum, with one or with all largest positions counted, and share at which the radius $\bar\varepsilon_t$ of Proposition~\ref{prop:apriori} covers $\varepsilon$, at each of the 11 radii evaluated (box constraint, no turnover constraint)}
\label{fig:e3}
\end{figure}

With all largest positions counted, the condition of Proposition~\ref{prop:threshold} holds at the robust optimum at every date and radius (Table~\ref{tab:e3}, Fig.~\ref{fig:e3}). The robust optima hold several positions of equal largest weight, a median of 8 for $\varepsilon\ge0.02$, so the transport capacity $C(w,\tau)$ is several times that of a single position: its minimum across dates is 0.15 at $\varepsilon=0$ and 0.53 at $\varepsilon=0.02$. Counting one largest position only, the condition holds at every date for $\varepsilon\le0.075$, at 42\% of dates for $\varepsilon=0.10$, and at none for $\varepsilon\ge0.15$, with a median threshold of about 0.09 and a minimum across dates of 0.046 to 0.077, depending on the radius. The gap between the two columns of Table~\ref{tab:e3} is therefore an effect of ties in the largest weight, consistent with the convergence of the robust portfolios towards equal weights as the radius grows \citep[Proposition~7.2]{mohajerinEsfahaniKuhn2018_wassersteinDRO}. The radius $\bar\varepsilon_t$ of Proposition~\ref{prop:apriori}, computed from each estimation window before solving, lies between 0.067 and 0.080. It covers every date for $\varepsilon\le0.05$, including the E1 radius $\varepsilon=0.02$, 59 of the 60 dates for $\varepsilon=0.075$, and none for $\varepsilon\ge0.10$. The optimal values of the robust and penalized problems agree to within $3\times10^{-13}$ at every date and radius, and the returned solutions agree to within $3.8\times10^{-12}$ in $\ell_1$ norm. The implied penalty $\varepsilon\beta\max_iw_i$ grows from 0.009 to 0.38 per month in objective units over the grid. Because the optimal $\tau$ is not unique, the conditions are evaluated at the solution returned by the solver; the supplementary material reports the conventions and a re-execution with another solver version.

\begin{table}[htbp]
\centering
\caption{E3: robust (Proposition~\ref{prop:lp}) versus penalized (Corollary~\ref{cor:reg}) problem over the 60 decision dates. One: share of dates at which the condition of Proposition~\ref{prop:threshold} holds at the robust optimum when only one largest position is counted; Threshold: its median across dates; All: share of dates at which the condition of Proposition~\ref{prop:threshold} holds with all largest positions counted (ties at absolute tolerance $10^{-8}$); Tied: median number of largest positions; $\varepsilon\le\bar\varepsilon_t$: share of dates at which the radius of Proposition~\ref{prop:apriori} covers $\varepsilon$; Max gap: largest absolute difference of optimal values; Penalty: mean of $\varepsilon\beta\max_iw_i$ at the penalized optimum}
\label{tab:e3}
\small
\setlength{\tabcolsep}{4pt}
\begin{tabular}{rrrrrrrr}
\toprule
 & \multicolumn{2}{c}{One largest position} & \multicolumn{2}{c}{All largest positions} & & & \\
\cmidrule(lr){2-3}\cmidrule(lr){4-5}
$\varepsilon$ & Share & Threshold & Share & Tied & $\varepsilon\le\bar\varepsilon_t$ & Max gap & Penalty \\
\midrule
0.000 & 1.00 & 0.094 & 1.00 & 3 & 1.00 & $<10^{-15}$ & 0.000 \\
0.005 & 1.00 & 0.094 & 1.00 & 5 & 1.00 & $8\times10^{-15}$ & 0.009 \\
0.010 & 1.00 & 0.093 & 1.00 & 6 & 1.00 & $6\times10^{-15}$ & 0.016 \\
0.020 & 1.00 & 0.093 & 1.00 & 8 & 1.00 & $3\times10^{-13}$ & 0.026 \\
0.030 & 1.00 & 0.093 & 1.00 & 8 & 1.00 & $2\times10^{-15}$ & 0.038 \\
0.050 & 1.00 & 0.094 & 1.00 & 8 & 1.00 & $7\times10^{-15}$ & 0.063 \\
0.075 & 1.00 & 0.094 & 1.00 & 8 & 0.98 & $5\times10^{-15}$ & 0.095 \\
0.100 & 0.42 & 0.094 & 1.00 & 8 & 0.00 & $6\times10^{-15}$ & 0.126 \\
0.150 & 0.00 & 0.093 & 1.00 & 8 & 0.00 & $3\times10^{-14}$ & 0.189 \\
0.200 & 0.00 & 0.094 & 1.00 & 8 & 0.00 & $6\times10^{-15}$ & 0.252 \\
0.300 & 0.00 & 0.095 & 1.00 & 8 & 0.00 & $1\times10^{-14}$ & 0.378 \\
\bottomrule
\end{tabular}
\end{table}

\FloatBarrier
\section{Discussion}
\label{sec:discussion}

\paragraph{Attribution as a source of constraint uncertainty.} The central finding of E1 is that compliance with a carbon cap depends on the attribution convention of both the coefficients and the cap. A portfolio that meets the cap on nominal coefficients fails it in every month when its own WACI is recomputed with full-facility emissions and the cap is not, partly by construction. With the cap re-based on the same convention, the nominal Wasserstein portfolio still fails it in 25 of 60 months. Attribution-informed box constraints remove these failures under the re-based cap and all but six marginal ones under the original cap. The benchmarks separate two lessons: uniform tightening of the same strength complies less often and costs more, so the issuer-level attribution information matters; where the alternative convention is known, however, stating the cap on that convention is the cheaper way to comply, and the box's additional measurement allowance is justified only by measurement uncertainty that E1 cannot evaluate. The uncertainty that matters here is a property of the accounting convention, not of noise, and it is concentrated in a few issuers with jointly owned plants. Over the single period studied, robustness was accompanied by slightly lower returns under empirical Mean--CVaR and by higher returns and a lower CVaR under Wasserstein Mean--CVaR; these differences were not tested. The budgeted set illustrates a general point for constraint robustification: its budget restricts the worst case only for portfolios with more positions than the budget, so it should be related to the number of holdings the optimizer is likely to choose rather than to the size of the universe.

\paragraph{Reliability tiers.} The tiers provide a structured way to bring heterogeneous evidence into uncertainty modelling. The documentary pilot shows that they can be assigned to real disclosures by a deterministic rule from coded evidence, and E2 shows how they behave when their information content is controlled. The comparison with uniform sets depends on the matching basis because the tier-aware set changes both the size and the allocation of conservatism. One explanation, consistent with the advantage that matching at optimized weights gives even to uninformative tiers (S2), is that a matching rule based on the optimized portfolio credits the tier-aware set with the reallocation it induces. Reporting more than one matching basis is therefore part of evaluating reliability-dependent sets, not a robustness check.

\paragraph{Wasserstein regularization.} Proposition~\ref{prop:threshold} turns the general regularization mechanism into an exact condition for a given decision, and Proposition~\ref{prop:apriori} into a radius that can be computed before solving. In our data, the robust optima hold several positions of equal largest weight, so their transport capacity is large and the exact condition holds at every radius evaluated; the condition that counts one largest position fails above 0.075 only because it ignores these ties. At the radius used in E1, $\varepsilon=0.02$, the radius of Proposition~\ref{prop:apriori} covers every date, so the Wasserstein problem acts as the empirical problem with a concentration penalty on the largest position without any check after solving.

\paragraph{Practical implications.} For index providers and benchmark designers, the attribution convention behind carbon coefficients should be part of the benchmark rule: a cap stated on one convention and evaluated on another can be violated without any change in the portfolio. For investors under carbon-capped mandates, an attribution-informed robust constraint makes this exposure explicit and quantifies the reallocation needed to remove it; the size of the required set is itself informative about how sensitive compliance is to the convention. Facility-level data are what make the attribution component computable issuer by issuer and allow disclosures to be corroborated. A reduction of GHGRP reporting would therefore not only remove a data source but also reduce the ability to construct and evaluate such constraints, since records reconstructed from facility data would disappear and corroborated disclosures could be downgraded.

\paragraph{Limitations and future research.} The data cover one sector and a fixed, survivorship-conditioned sample of 20 issuers, all of whose historical records are Tier~3, and the model covers Scope~1 emissions with single-period optimization and rolling re-estimation. Compliance is assessed against an alternative attribution, whose agreement with the attribution-informed sets is partly built in, or against simulated reference values whose distribution is assumed; with $\lambda=0.5$ the sets contain the full-facility coefficient for only 56\% of issuer-dates, and $\lambda=1$ raises this to 88\% at a higher ex-ante price (Section~\ref{sec:e1}). The GHGRP inputs come from one retrieved version of the files, not from contemporaneous vintages (Section~\ref{sec:data}). The tier rule tests for a conflict only where a boundary can be reconciled, so a record that leaves its boundary unstated cannot be flagged as conflicting, and it does not select among several admissible records for the same issuer-year; in the historical data each issuer-year has one record. The half-widths and the budget are policy choices, a third convention such as operational control may lie outside the interval spanned by the two used here, and the budgeted set has no probabilistic interpretation here. Where issuer-level reference values become available, for example through mandated assured disclosures, the half-widths could be calibrated statistically, for instance by one-sided split conformal prediction applied tier by tier to pairs of original and superseding records \citep{lei2018}. Attribution sets spanning more than two conventions, multi-sector samples, and multi-period formulations with tier transitions are further directions.

\section{Conclusion}
\label{sec:conclusion}

Uncertainty in carbon-constraint coefficients arises largely from accounting conventions and from the reliability and timing of records, not from statistical noise. Uncertainty sets built from the spread between attribution conventions, refined by deterministic reliability tiers and restricted to records available at the decision date, give tractable box and budgeted constraints that combine with empirical or Wasserstein Mean--CVaR, and an exact condition, together with a radius computable before solving, determines when the support-constrained Wasserstein problem coincides with its penalized form. For 20 U.S. electric utilities, nominal caps were exceeded in every month under full-facility attribution, partly by construction, and in 25 months by the Wasserstein portfolio even against a cap re-based on the same convention, whereas attribution-informed box constraints exceeded the original cap in at most six months, by at most 0.09\%, and the re-based cap never. They complied more often and at a lower ex-ante price than a uniform tightening of matched conservatism, but at a higher price than a cap stated directly on full-facility coefficients. Whether reliability information improves constraint satisfaction depends on how conservatism is matched. Carbon-capped mandates should therefore state the attribution convention behind their coefficients and treat the remaining ambiguity explicitly in portfolio construction.

\begin{appendices}
\section{Proofs}
\label{app:proofs}

\paragraph{Proof of Lemma~\ref{lem:tier}.} The rows of Table~\ref{tab:tier-rules} are tested in order and the first match is taken, so at most one tier is assigned. It remains to show that some row always matches. $D_i$ takes exactly one of three values. If $D_i=\text{none}$, the Tier~4 row matches. If $D_i=\text{reconstructed}$, either a Tier~4 condition holds or the Tier~3 row matches. If $D_i=\text{direct}$ and no Tier~4 condition holds, the Tier~3 row does not apply; the record then satisfies the Tier~1 conditions or, failing them, falls under the Tier~2 row, which covers every remaining direct record. Under the conventions for $\psi_i=\text{n/a}$, every condition evaluates to true or false and is a function of the listed fields and parameters only, which gives the second statement. $\square$

\paragraph{Proof of Lemma~\ref{lem:turnover}.} Let $v_i=w^{\mathrm{pre}}_{i,t}$ for $i\in\mathcal{I}^{\mathrm{adm}}_t$, with $v_i=0$ for new entrants, so that $\sum_iv_i=1-s_t$, and let $u_i=\min\{v_i,\bar w_{i,t}\}$, so that $\sum_iu_i=1-s_t-e_t$. The capacities $\bar w_{i,t}-u_i\ge0$ sum to $\sum_i\bar w_{i,t}-(1-s_t-e_t)\ge s_t+e_t$. Hence there is $y\ge0$ with $y_i\le\bar w_{i,t}-u_i$ and $\sum_iy_i=s_t+e_t$. The portfolio $w=u+y$ satisfies $w\ge0$, $\mathbf{1}^\top w=1$, and $w_i\le\bar w_{i,t}$, and by the triangle inequality $\sum_i|w_i-v_i|\le\sum_i(v_i-u_i)+\sum_iy_i=e_t+s_t+e_t\le\kappa_t+s_t$, where the last step uses $e_t\le\kappa_t/2$. $\square$

\paragraph{Proof of Proposition~\ref{prop:box}.} The objective $\sum_iw_ic_i$ is separable, and each term is nondecreasing in $c_i$ because $w_i\ge0$. The maximum over the box is therefore attained at the upper endpoints $c_i=\hat c_{i,t}+\delta_{i,t}$ \citep{soyster1973}. $\square$

\paragraph{Proof of Proposition~\ref{prop:budget}.} For $w\ge0$, $\max_{c\in\mathcal{U}^\Gamma}\sum_iw_ic_i=\sum_iw_i\hat c_{i,t}+\max\{\sum_i\delta_{i,t}w_iz_i:z\in[-1,1]^m,\sum_i|z_i|\le\Gamma\}$. Since $\delta_{i,t}w_i\ge0$, the inner maximum is attained with $z\ge0$ and equals $\max\{\sum_i\delta_{i,t}w_iv_i:0\le v\le\mathbf{1},\ \mathbf{1}^\top v\le\Gamma\}$. This linear program is feasible and bounded, so by strong duality it equals $\min\{\Gamma\pi+\sum_ip_i:\pi+p_i\ge\delta_{i,t}w_i,\ \pi\ge0,\ p\ge0\}$, as in \citet{bertsimasSim2004}. Substituting gives~\eqref{eq:budget-rc}. For $\Gamma=0$ the inner maximum is zero; for $\Gamma\ge m$ the budget constraint is slack and the box case follows. $\square$

\paragraph{Proof of Proposition~\ref{prop:lp}.} The loss~\eqref{eq:loss} is the maximum of two affine functions of $r$, the support is the polyhedron $\{r:-r\le\mathbf{1}\}$, and the transport cost is the $\ell_1$ norm, whose dual is the $\ell_\infty$ norm. By the reformulation of \citet{mohajerinEsfahaniKuhn2018_wassersteinDRO} for piecewise-affine losses over polyhedral supports, $\sup_{\mathbb{Q}\in\mathcal{B}_\varepsilon}\mathbb{E}_{\mathbb{Q}}[\ell]$ equals the minimum of $\lambda\varepsilon+N^{-1}\sum_ns_n$ subject to $b_k+a_k^\top\hat r_n+\gamma_{nk}^\top(\mathbf{1}+\hat r_n)\le s_n$, $\|{-\gamma_{nk}}-a_k\|_\infty\le\lambda$, and $\gamma_{nk}\ge0$. Substituting $a_k=-\beta_kw$ gives the constraints stated, all of which are linear in $(w,\tau,\lambda,s,\gamma)$ jointly. Minimizing over $(w,\tau)$ jointly with the dual variables yields the program. $\square$

\paragraph{Proof of Corollary~\ref{cor:reg}.} With $\Xi=\mathbb{R}^m$ there are no $\gamma$ variables. The constraints become $\lambda\ge\|a_k\|_\infty=\beta_k\|w\|_\infty$ for $k=1,2$ and $s_n\ge\max_k(a_k^\top\hat r_n+b_k)=\ell(\hat r_n)$. Since $\beta\ge1$, the optimum is $\lambda=\beta\|w\|_\infty$ and $s_n=\ell(\hat r_n)$, and $\|w\|_\infty=\max_iw_i$ for $w\ge0$. $\square$

\paragraph{Proof of Proposition~\ref{prop:threshold}.} Write $\bar w=\max_iw_i>0$ and $s(r)=-r^\top w$. As a function of $s$, the loss~\eqref{eq:loss} is convex and piecewise affine with slope $1$ below $\tau$ and slope $\beta=1+\rho/(1-\alpha)>1$ above it. \emph{Upper bound.} Every distribution supported on $\Xi$ is a distribution on $\mathbb{R}^m$ at the same transport distance, so the support-restricted ball is contained in the unrestricted one and its worst-case expectation is at most the value $\mathbb{E}_{\widehat{\mathbb{P}}}[\ell]+\varepsilon\beta\bar w$ of Corollary~\ref{cor:reg}.
\emph{Sufficiency.} Since $\hat r_n\in\Xi$, $1+\hat r_{n,i}\ge0$. If $\varepsilon\le C(w,\tau)$, choose $d_{n,i}\in[0,1+\hat r_{n,i}]$ for $n\in\mathcal{T}$, $i\in\mathcal{I}^\star$, with $N^{-1}\sum_{n,i}d_{n,i}=\varepsilon$. Let $\mathbb{Q}$ move each atom $\hat r_n$, $n\in\mathcal{T}$, to $\hat r_n-\sum_{i\in\mathcal{I}^\star}d_{n,i}e_i$ and leave the other atoms in place. The moved atoms lie in $\Xi$. The coupling that moves each atom to its new position has cost $N^{-1}\sum_{n,i}d_{n,i}=\varepsilon$, so $d_W(\mathbb{Q},\widehat{\mathbb{P}})\le\varepsilon$ and $\mathbb{Q}\in\mathcal{B}_\varepsilon$. For $n\in\mathcal{T}$, $s$ increases by $\bar w\sum_id_{n,i}\ge0$ from a point at or above $\tau$, so the loss increases by exactly $\beta\bar w\sum_id_{n,i}$. Hence $\mathbb{E}_{\mathbb{Q}}[\ell]=\mathbb{E}_{\widehat{\mathbb{P}}}[\ell]+\varepsilon\beta\bar w$, which attains the upper bound.
\emph{Necessity.} Let $\varepsilon>C(w,\tau)$, let $\mathbb{Q}\in\mathcal{B}_\varepsilon$, and for $\eta>0$ let $\pi$ be a coupling of $\widehat{\mathbb{P}}$ and $\mathbb{Q}$ with cost at most $\varepsilon+\eta$. For a move of atom $n$ to $r'\in\Xi$, write $\Delta=\hat r_n-r'$, $a=\sum_{i\in\mathcal{I}^\star}\Delta_i^+$ and $b=\sum_{i\notin\mathcal{I}^\star}\Delta_i^+$. Then $s(r')-s(\hat r_n)=w^\top\Delta\le\bar wa+w_{(2)}b$, where $w_{(2)}<\bar w$ is the largest weight outside $\mathcal{I}^\star$ ($0$ if there is none), $a+b\le\|\Delta\|_1$, and $a\le\kappa_n:=\sum_{i\in\mathcal{I}^\star}(1+\hat r_{n,i})$ because $r'\ge-\mathbf{1}$. Since the loss is nondecreasing in $s$ with slopes at most $\beta$, the loss increases by at most $\beta(\bar wa+w_{(2)}b)$. If $n\notin\mathcal{T}$, then $s(\hat r_n)=\tau-g_n$ with $g_n>0$, the first $g_n$ units of increase in $s$ have slope $1$, and the increase is at most $\beta(\bar wa+w_{(2)}b)-(\beta-1)\min(\bar wa+w_{(2)}b,g_n)\le\beta(\bar wa+w_{(2)}b)-(\beta-1)\min(\bar wa,g_n)\le\beta(\bar wa+w_{(2)}b)-(\beta-1)\mu a$, with $\mu=\min\{\bar w,\min_{n\notin\mathcal{T},\kappa_n>0}g_n/\kappa_n\}>0$. Averaging over $\pi$, let $A_{\mathcal{T}}$, $A_{\mathrm{out}}$ and $B$ be the expected values of $N^{-1}a$ summed over $n\in\mathcal{T}$, of $N^{-1}a$ summed over $n\notin\mathcal{T}$, and of $N^{-1}b$ summed over all $n$. Then $A_{\mathcal{T}}\le C(w,\tau)$, $A_{\mathcal{T}}+A_{\mathrm{out}}+B\le\varepsilon+\eta$, and
\[
\mathbb{E}_{\mathbb{Q}}[\ell]-\mathbb{E}_{\widehat{\mathbb{P}}}[\ell]\le\beta\bar w(\varepsilon+\eta)-\delta\big(\varepsilon+\eta-A_{\mathcal{T}}\big)\le\beta\bar w(\varepsilon+\eta)-\delta\big(\varepsilon-C(w,\tau)\big),
\]
with $\delta=\min\{\beta\bar w,\ \beta(\bar w-w_{(2)}),\ (\beta-1)\mu\}>0$: transport not used on the tail scenarios in the coordinates $\mathcal{I}^\star$ is either wasted, spent in a coordinate with a smaller weight, or spent partly in the slope-$1$ piece. Letting $\eta\to0$ and taking the supremum over $\mathbb{Q}$, the worst-case expectation is at most the value of Corollary~\ref{cor:reg} minus $\delta(\varepsilon-C(w,\tau))$, hence strictly below it. $\square$

\paragraph{Proof of Proposition~\ref{prop:apriori}.} Fix a feasible $w$; then $w\ge0$, $w\ne0$, and write $\bar w=\max_iw_i$ and $s_n=-\hat r_n^\top w$. By Corollary~\ref{cor:threshold-opt}(i), $\min_\tau F(w,\tau)\le\min_\tau F_{\mathrm{pen}}(w,\tau)$. For the reverse inequality, let $\mathcal{J}$ index $j$ scenarios with the largest values of $s_n$, and let $i^\star\in\arg\max_iw_i$. Because $N^{-1}\sum_{n\in\mathcal{J}}(1+\hat r_{n,i^\star})\ge\bar\varepsilon\ge\varepsilon$, there are $d_n\in[0,1+\hat r_{n,i^\star}]$, $n\in\mathcal{J}$, with $N^{-1}\sum_{n\in\mathcal{J}}d_n=\varepsilon$. The distribution $\mathbb{Q}$ that moves each $\hat r_n$, $n\in\mathcal{J}$, to $\hat r_n-d_ne_{i^\star}$ belongs to $\mathcal{B}_\varepsilon$, as in the proof of Proposition~\ref{prop:threshold}. Under $\mathbb{Q}$ the mean of $s$ increases by $\bar w\varepsilon$, the $j$ largest values of $s$ are still those indexed by $\mathcal{J}$, each increased by $\bar wd_n$, and all other values are unchanged. For a distribution with $N$ equally likely atoms \citep{rockafellarUryasev2002}, $\mathrm{CVaR}_\alpha(s)=\frac{1}{(1-\alpha)N}\big(\sum_{k\le j}s_{(k)}+((1-\alpha)N-j)\,s_{(j+1)}\big)$, where $s_{(k)}$ is the $k$-th largest value; hence $\mathrm{CVaR}^{\mathbb{Q}}_\alpha(s)=\mathrm{CVaR}^{\widehat{\mathbb{P}}}_\alpha(s)+\bar w\varepsilon/(1-\alpha)$. Using $\min_\tau\mathbb{E}_{\mathbb{P}}[\ell]=\rho\,\mathrm{CVaR}^{\mathbb{P}}_\alpha(s)+\mathbb{E}_{\mathbb{P}}[s]$,
\begin{align*}
\min_\tau F(w,\tau)&\ge\min_\tau\mathbb{E}_{\mathbb{Q}}[\ell(r;w,\tau)]=\min_\tau\mathbb{E}_{\widehat{\mathbb{P}}}[\ell(r;w,\tau)]+\varepsilon\bar w\Big(1+\frac{\rho}{1-\alpha}\Big)\\
&=\min_\tau F_{\mathrm{pen}}(w,\tau).
\end{align*}
Thus $\min_\tau F(w,\tau)=\min_\tau F_{\mathrm{pen}}(w,\tau)$ for every $w\ge0$, $w\ne0$, and the two problems have the same optimal value and the same optimal portfolios. Moreover, $\sup_{\mathbb{Q}'\in\mathcal{B}_\varepsilon}\min_\tau\mathbb{E}_{\mathbb{Q}'}[\ell]\ge\min_\tau\mathbb{E}_{\mathbb{Q}}[\ell]=\min_\tau F(w,\tau)\ge\sup_{\mathbb{Q}'\in\mathcal{B}_\varepsilon}\min_\tau\mathbb{E}_{\mathbb{Q}'}[\ell]$, where the last inequality holds in general; hence the minimum over $\tau$ and the supremum over the ball can be interchanged. $\square$

\paragraph{Proof of Corollary~\ref{cor:threshold-opt}.} (i) is the upper-bound part of the proof of Proposition~\ref{prop:threshold}, which holds for every $(w,\tau)$. For (ii), Proposition~\ref{prop:threshold} gives $F(w^\circ,\tau^\circ)=F_{\mathrm{pen}}(w^\circ,\tau^\circ)$, so $\min F_{\mathrm{pen}}\le F_{\mathrm{pen}}(w^\circ,\tau^\circ)=F(w^\circ,\tau^\circ)=\min F\le\min F_{\mathrm{pen}}$, where the last step is (i). All terms are therefore equal. For (iii), let $(w',\tau')$ be optimal for the penalized problem. By (i) and (ii), $F(w',\tau')\le F_{\mathrm{pen}}(w',\tau')=\min F_{\mathrm{pen}}=\min F$, so $(w',\tau')$ is optimal for the robust problem; part (iii) uses only that the two optimal values coincide. $\square$

\end{appendices}

\section*{Declarations}

\paragraph{Funding.}
No funding was received for conducting this study.

\paragraph{Competing interests.}
The authors declare no competing interests.

\paragraph{Data availability.}
The original data are publicly accessible through the
U.S. Environmental Protection Agency
\citep{epaGhgrpData,epaEchoDownloads,epaCampd},
SEC EDGAR \citep{secXbrlApi}, Yahoo Finance, and
corporate disclosures, as detailed in the supplementary
material. The processed datasets are available from the
corresponding author upon reasonable request, subject
to the original data providers' terms.

\paragraph{Code availability.}
The computational code, experimental configurations,
and random seeds are available upon reasonable request
for verification.

\paragraph{Use of AI tools.}
Generative AI tools were used to assist with manuscript
preparation, language refinement, and literature
organization. The authors reviewed and verified the
resulting material and take full responsibility for the
scientific work and final manuscript.

\bibliographystyle{plainnat}
\bibliography{Bibliography}

\end{document}